\documentclass[aps,prd,onecolumn,amsmath,amssymb,nofootinbib,11pt]{revtex4-2}

\usepackage{hyperref}
 \hypersetup{
     colorlinks=true,
     linkcolor=black,
     filecolor=blue,
     citecolor=blue,
     urlcolor=cyan,
     pdfencoding=auto,
     pdftitle={Charged-particle motion in the five-dimensional charged rotating AdS black hole in closed form},
     pdfauthor={\"Ozg\"ur Sar\i o\u{g}lu, Enes Y\i lmaz},
     }

\newcommand{\Xir}{\Xi_r}
\newcommand{\Xii}{\Xi_i}
\newcommand{\Xia}{\Xi_a}
\newcommand{\Xib}{\Xi_b}
\newcommand{\Ri}{R_i}
\newcommand{\Rj}{R_j}
\newcommand{\rhs}{\rho^{2}}
\newcommand{\rhf}{\rho^{4}}
\newcommand{\chit}{\chi}
\newcommand{\Dth}{\Delta_\theta}
\newcommand{\kap}{\kappa}
\newcommand{\kah}{\widehat{\kappa}}
\newcommand{\Ycal}{{\mathcal Y}}
\newcommand{\Ecal}{{\mathcal E}}
\newcommand{\eps}{\varepsilon}
\newcommand{\Rcal}{{\mathcal R}}
\newcommand{\Tcal}{{\mathcal T}}
\newcommand{\Kcal}{{\mathcal K}}
\newcommand{\ph}{\varphi}
\newcommand{\dd}{\mathrm{d}}

\newcommand{\Dr}{\Delta_r}
\newcommand{\kf}{k}
\newcommand{\nf}{\nu}
\newcommand{\om}{\omega}
\newcommand{\gh}{\widehat{g}}
\newcommand{\lv}{\ell}
\newcommand{\nv}{n}
\newcommand{\lch}{\ell_q}
\newcommand{\Pcal}{{\mathcal P}}
\newcommand{\Ncal}{{\mathcal N}}
\newcommand{\Psq}{\Psi_q}
\newcommand{\Qcal}{{\mathcal Q}}
\newcommand{\Xcal}{{\mathcal X}}

\allowdisplaybreaks[4]

\newcommand{\arxiv}[1]{%
  \mbox{[\href{https://arxiv.org/abs/#1}{\textcolor{magenta}{\ttfamily arXiv:#1}}]}}

\DeclareTextCommand{\textunderscore}{OT1}{\leavevmode{\ttfamily\char95}}

\begin{document}

\title{Charged-particle motion in the five-dimensional charged rotating%
       \texorpdfstring{\\}{ }AdS black hole in closed form}

\author{{\"O}zg{\"u}r Sar{\i}o\u{g}lu}
\email[Contact author: ]{sarioglu@metu.edu.tr}
\affiliation{Department of Physics, Faculty of Arts and Sciences,\\
              Middle East Technical University, 06800, Ankara, Turkey}

\author{Enes Y{\i}lmaz}
\email{enes.yilmaz\_02@metu.edu.tr}
\affiliation{Department of Physics, Faculty of Arts and Sciences,\\
              Middle East Technical University, 06800, Ankara, Turkey}

\date{December 6, 2026}

\begin{abstract}
The Hamilton--Jacobi equation separates in Boyer--Lindquist coordinates for a
charged test particle on the five-dimensional charged rotating AdS black hole
of minimal gauged supergravity, but its orbits have not been integrated. We
give them in closed form, for unequal rotation parameters and for arbitrary
charges of the black hole and of the particle. Neither charge changes the
degree of the orbital polynomials, which stay quartic in dimensionless
variables, or cubic along null orbits, so a theorem of Biermann and
Weierstrass yields the radial and the
polar coordinate as one pair of manifestly real formulas, parametrized by an
arbitrary point of the orbit rather than by a turning point. The time
coordinate and the two azimuthal angles generically follow by elliptic
integrals of the third kind whose residues carry the charged superradiance
bracket. The
affine parameter follows by integrals of the third kind along timelike
orbits and of the second kind along null ones. Five limits are taken, among
them the supersymmetric
black hole, whose degenerate horizon turns a simple pole of the time
quadrature into a double one that costs no new transcendent. The charged
Klein--Gordon equation separates the same way, and its indicial exponents at
a horizon return that same bracket. That the degree stays quartic is special to five
dimensions. In four, the same count gives six for a massive particle when the
cosmological constant does not vanish, so there the charged orbits remain
hyperelliptic.
\end{abstract}

\maketitle

\section{Introduction}\label{sec:intro}

The timelike and null geodesics of the five-dimensional Kerr--(A)dS black
hole were put into closed form in \cite{Sarioglu:2026fkx}. A single pair of
formulas covers the radial and the polar motion there, whatever the root
structure of the two quartics that govern them. The expressions are
manifestly real, and they are parametrized by an arbitrary point of the
orbit rather than by a turning point, so that no turning point has to be
located first. The instrument is a theorem of Biermann and Weierstrass, which solves
\( (\dd y/\dd z)^{2} = f(y) \) for a quartic $f$ about an arbitrary point of
the solution. The time coordinate and the two azimuthal angles follow from
elliptic integrals of the third kind whose residues are known in closed
form. So does the affine parameter along timelike orbits, while along null
ones it needs integrals of the second kind. That paper closes by naming three things left
undone, and the present one is all three.

The charged generalization of that black hole is known. The general
non-extremal rotating charged solution of five-dimensional minimal gauged
supergravity was found in \cite{Chong:2005hr}. It carries a mass, two
independent rotation parameters and an electric charge, and it solves the
Einstein--Maxwell--Chern--Simons equations with a negative cosmological
constant.

Its orbits have been approached from two sides, and the two have not met.
With the cosmological constant kept, the neutral geodesics were separated in
\cite{Contreras:2020kgy}, where the first-order system and the effective
potentials are given and the shadow is computed numerically. That paper does
not integrate the system. With the cosmological constant switched off, so
that the spacetime becomes asymptotically flat, the neutral geodesics have
been integrated in terms of Weierstrass functions in
\cite{Paranjape:2016oly}. At the supersymmetric point, and there only for
two equal rotation parameters, they are solved in the same functions in
\cite{Drawer:2020mpw}. Charged orbits are treated in none of the three.

What exists for a charged particle is the structure rather than the orbits.
In the asymptotically flat member of the family the rank-two Killing tensor
still yields a constant of motion once the particle carries charge, and the
four constants so obtained Poisson commute \cite{Igata:2010ny}. On the full
solution the charged Hamilton--Jacobi equation separates, and so do the
charged field equations, the complex Klein--Gordon equation outright and the
Dirac equation once a counter-term is added to the Dirac operator
\cite{Wu:2009ug}. The nearest charged-particle orbit
calculation we are aware of sits in a different five-dimensional
Einstein--Maxwell--Chern--Simons background, the G\"odel universe
\cite{Eickhoff:2018msh}. Charged test particles on the black hole itself are
proposed as a problem in \cite{Grunau:2017uwv} and are left untreated in
\cite{Drawer:2020mpw}.

This paper treats them, for unequal rotation parameters and with both
charges arbitrary, and four things are reported. The first is a statement
about degrees. Neither charge reaches the polar equation. In the radial
equation the black hole's charge adds a constant to the cubic whose positive
zeros are the horizons, and a term linear in the energy and the angular
momenta to the combination of momenta that appears there squared. The
particle's charge only shifts that combination, by a constant proportional
to both charges. Together they
change only the three lowest coefficients of the radial polynomial. Both
orbital polynomials therefore stay
quartic, with the same leading coefficients proportional to the product of
the cosmological constant and the causal normalization $\eps$ as in
\cite{Sarioglu:2026fkx}, so the construction given there applies here as it
stands.

The second is the solution itself. The radial and polar motions, the time
coordinate, the two azimuthal angles and the affine parameter are all
obtained in closed form, in terms of the Weierstrass
functions $\wp$, $\zeta$ and $\sigma$ alone. The two charges enter in three
places only, and the residues of the third-kind integrals in the time
coordinate and the two angles carry the charged superradiance bracket \( E - \sum_i \Omega_i \ell_i + e\Phi \), with
$\Omega_i$ the angular velocities of the horizon and $\Phi$ its electrostatic
potential. The same $\Omega_i$ turns the residues of the time into those of
each azimuthal angle.

The third is the set of limits, which is where the result is tested.
Switching off the black hole's charge returns \cite{Sarioglu:2026fkx},
whatever the charge of the particle, switching off the cosmological
constant returns the asymptotically flat solution and with it
the polynomials of \cite{Paranjape:2016oly}, and switching off everything
returns Myers--Perry \cite{Myers:1986un}. Equal rotations make the polar sector elementary. The
supersymmetric black hole is the one case that changes the method rather
than the answer. There the radial structure function acquires a double zero,
the time quadrature a double pole, and the pole is integrated by
differentiating the third-kind integral with respect to its parameter, which
introduces no new transcendent. The residue bracket takes the form of the
supersymmetry relation of \cite{Chong:2005hr}, read for the test particle. A
particle for which the bracket vanishes loses the double pole, but its
radial polynomial then has at least a double zero at the horizon, so it
reaches the horizon, if at all, only asymptotically.

The fourth is a contrast with four dimensions. There too neither charge
changes the degree of the radial polynomial. For a massive particle and a
nonzero cosmological constant, however, the degree they leave alone is six
rather than four, and the orbit generically lives on a curve of genus two.
As far as we have found, the charged four-dimensional problem is therefore
open because it has not been carried out, not because the charge makes it
harder.

The paper is organized as follows. Section~\ref{sec:metric} records the
solution of \cite{Chong:2005hr} in Boyer--Lindquist form, fixes the notation
and inverts the metric, the inverse following from a rank-two Kerr--Schild
structure. Section~\ref{sec:hj} separates the Hamilton--Jacobi equation for
a charged particle and isolates the single new term the charge brings.
Section~\ref{sec:firstorder} turns the separated system into first-order
form, reparametrizes it by the Mino parameter, passes to dimensionless
variables and extracts the two quartics. Section~\ref{sec:bw} is the
solution, taking the radial and polar coordinates first and then the time
coordinate, the two azimuthal angles and the affine parameter.
Section~\ref{sec:limits} works through the five special cases in turn.
Section~\ref{sec:conclusions} collects the conclusions, sets the
five-dimensional degrees against the four-dimensional ones in
Sec.~\ref{sec:d4}, and lists in Sec.~\ref{sec:outlook} what seems worth
doing next. Appendix~\ref{app:kg} carries the same separation over to the
charged Klein--Gordon equation and reads off its behavior at a horizon,
where the indicial exponents return the charged superradiance bracket that
the orbital residues already carry.

\section{The CCLP metric and its inverse}\label{sec:metric}

This section records the charged rotating anti-de~Sitter (AdS) black hole
of five-dimensional minimal gauged supergravity in the coordinates of its
discoverers, fixes the notation, and then transports it to the frame used
in \cite{Sarioglu:2026fkx}, in which its uncharged limit is literally Eq.~(1) of
\cite{Sarioglu:2026fkx}. It then inverts the metric. The inversion is not a repetition of
the uncharged one. Adding the charge turns the rank-one Kerr--Schild structure
of the uncharged metric into a rank-two one, and the inverse follows from a
$2\times 2$ matrix inversion rather than a scalar one. What comes out is
nevertheless as compact as the uncharged result, and the separability used in
Sec.~\ref{sec:hj} can again be read off from it.

\subsection{The solution and its structure functions}\label{sec:metricfns}

The general non-extremal charged rotating black hole of five-dimensional
minimal gauged supergravity was constructed in \cite{Chong:2005hr}. It
carries a mass parameter $m$, two independent
rotation parameters $a$ and $b$, a charge parameter $q$ and the gauge coupling
$g$, and it reduces to the five-dimensional Kerr--AdS solution of
\cite{Hawking:1998kw,Gibbons:2004uw} when $q=0$. In the coordinates
\( (t,\, r,\, \theta,\, \phi,\, \psi) \) of \cite{Chong:2005hr} the solution
reads\footnote{Here and below, a product of two one-forms standing in a line
element denotes the symmetrized product, so that \( \nf\,\om \) means
\( \frac{1}{2}(\nf_\mu\om_\nu + \om_\mu\nf_\nu)\,\dd x^{\mu}\dd x^{\nu} \).}
\begin{equation} \label{eq:cclp}
\begin{split}
  \dd s^{2}
  ={}& -\,\frac{\Dth \bigl[ (1+g^{2}r^{2})\rhs\,\dd t + 2q\,\nf \bigr]\dd t}
             {\Xia \Xib\, \rhs}
     \;+\; \frac{2q\,\nf\,\om}{\rhs}
     \;+\; \frac{f}{\rhf}
           \left( \frac{\Dth\,\dd t}{\Xia\Xib} - \om \right)^{\!\!2} \\[4pt]
     & +\; \frac{\rhs\,\dd r^{2}}{\Dr}
     \;+\; \frac{\rhs\,\dd\theta^{2}}{\Dth}
     \;+\; \frac{(r^{2}+a^{2})\sin^{2}\theta\,\dd\phi^{2}}{\Xia}
     \;+\; \frac{(r^{2}+b^{2})\cos^{2}\theta\,\dd\psi^{2}}{\Xib} \,,
\end{split}
\end{equation}
with the gauge potential
\begin{equation} \label{eq:gauge}
  A = \frac{\sqrt{3}\,q}{\rhs}
      \left( \frac{\Dth\,\dd t}{\Xia\Xib} - \om \right) .
\end{equation}
The two one-forms and the four functions appearing in \eqref{eq:cclp} are
\begin{align}
  \nf    &:= b \sin^{2}\theta\,\dd\phi + a \cos^{2}\theta\,\dd\psi \,,
  \label{eq:nu}\\[2pt]
  \om    &:= \frac{a \sin^{2}\theta\,\dd\phi}{\Xia}
             + \frac{b \cos^{2}\theta\,\dd\psi}{\Xib} \,,
  \label{eq:omega}\\[2pt]
  \rhs   &:= r^{2} + a^{2}\cos^{2}\theta + b^{2}\sin^{2}\theta \,,
  \label{eq:rho2}\\[2pt]
  \Dth   &:= 1 - a^{2}g^{2}\cos^{2}\theta - b^{2}g^{2}\sin^{2}\theta \,,
  \label{eq:Dth}\\[2pt]
  \Dr    &:= \frac{(r^{2}+a^{2})(r^{2}+b^{2})(1+g^{2}r^{2}) + q^{2} + 2abq}
                  {r^{2}} \;-\; 2m \,,
  \label{eq:Dr}\\[2pt]
  f      &:= 2m\rhs - q^{2} + 2abq\,g^{2}\rhs \,,
  \label{eq:f}
\end{align}
together with \( \Xia := 1 - a^{2}g^{2} \) and \( \Xib := 1 - b^{2}g^{2} \).
The azimuthal coordinates $\phi$ and $\psi$ are periodic with period $2\pi$,
and \( \theta \in [0,\pi/2] \), the two endpoints being the axes of the two
rotation planes.

Equations \eqref{eq:cclp}--\eqref{eq:f} solve the equations of motion of
minimal five-dimensional gauged supergravity, which follow from the
Lagrangian of \cite{Chong:2005hr},
\begin{equation} \label{eq:lagr}
  {\mathcal L} = (R + 12g^{2})\ast\mathbf{1}
                 - \frac{1}{2}\ast\!F \wedge F
                 + \frac{1}{3\sqrt{3}}\,F \wedge F \wedge A \,,
  \qquad F = \dd A \,,
\end{equation}
whose Einstein equation reads
\begin{equation} \label{eq:einstein}
  R_{\mu\nu} = -4g^{2} g_{\mu\nu}
               + \frac{1}{2}\left( F_{\mu\alpha}F_{\nu}{}^{\alpha}
                 - \frac{1}{6}\,g_{\mu\nu} F_{\alpha\beta}F^{\alpha\beta}
                 \right) .
\end{equation}
Two changes of notation bring \eqref{eq:cclp} into the conventions of
\cite{Sarioglu:2026fkx}, and we make both at once. The first is to trade the
gauge coupling for
\begin{equation} \label{eq:lambda}
  \lambda := -\,g^{2} \,,
\end{equation}
so that AdS is $\lambda < 0$. The second is to relabel the two
rotation parameters and the two azimuthal angles as
\( a_1 := a \), \( a_2 := b \), \( \mu_1 = \sin\theta \),
\( \mu_2 = \cos\theta \), with $i$ and $j$ running over $1$ and $2$ and
repeated indices summed wherever no summation sign appears. We also write
\( M := m \) for the mass parameter, which is the symbol used in
\cite{Sarioglu:2026fkx}. The abbreviations
of \cite{Sarioglu:2026fkx} are then inherited unchanged,
\begin{equation} \label{eq:abbrev}
  \Xii := 1 + \lambda a_i^{2} \,, \qquad
  \Xir := 1 - \lambda r^{2} \,, \qquad
  \Ri  := r^{2} + a_i^{2} \,,
\end{equation}
as are
\begin{equation} \label{eq:carried}
  \chit := a^{2}\mu_2^{2} + b^{2}\mu_1^{2} \,, \quad
  \rhs = r^{2} + \chit \,, \quad
  \Dth = 1 + \lambda\chit \,, \quad
  V := \frac{\Xir R_1 R_2}{r^{2}} \,, \quad
  W := \sum_{i=1}^{2}\frac{\mu_i^{2}}{\Xii} = \frac{\Dth}{\Xia\Xib} \,,
\end{equation}
and with them the pairing \( \Dth - \Xir = \lambda\rhs \) and the identity
\( \Xii - \Xir = \lambda \Ri \) on which the separation turns. In this
notation the radial function \eqref{eq:Dr} and the scalar \eqref{eq:f} are
\begin{equation} \label{eq:DrV}
  \Dr = V - 2M + \frac{q^{2} + 2abq}{r^{2}} \,,
  \qquad
  \frac{f}{\rhs} = 2M - 2\lambda a b q - \frac{q^{2}}{\rhs} \,,
\end{equation}
which displays what the charge does: it shifts the radial function of
\cite{Sarioglu:2026fkx} by a term in $r^{-2}$ and no more, and it turns the
constant numerator $2M$ of the Kerr--Schild term into one that depends on
$\theta$ through $\rhs$, exactly as $2Mr \to 2Mr - Q^{2}$ does in four
dimensions. Both observations are used in Sec.~\ref{sec:rescaled}, where
they are what keeps the radial polynomial quartic.

\subsubsection*{The frame at infinity}

One point has to be settled before \eqref{eq:cclp} can be compared with
anything in \cite{Sarioglu:2026fkx}, and it is not a matter of names. The
coordinates of \cite{Chong:2005hr} are non-rotating at infinity, whereas those
of \cite{Hawking:1998kw} used in \cite{Sarioglu:2026fkx} rotate. Writing
\( \Omega_i(\infty) := \lim_{r \to \infty} \bigl( -g_{t\ph_i}/g_{\ph_i\ph_i}
\bigr) \), one has \( \Omega_i(\infty) = 0 \) for \eqref{eq:cclp}, while the
coordinates \( (\tau, r, \theta, \ph_1, \ph_2) \) of \cite{Sarioglu:2026fkx},
defined by
\begin{equation} \label{eq:frame}
  \tau = t \,, \qquad
  \phi = \ph_1 - \lambda a\,\tau \,, \qquad
  \psi = \ph_2 - \lambda b\,\tau \,,
\end{equation}
give \( \Omega_i(\infty) = \lambda a_i \). The two frames are therefore not
interchangeable, and a comparison made without \eqref{eq:frame} fails in the
$tt$, $t\phi$ and $t\psi$ components even at $q=0$.

The transformation \eqref{eq:frame} is worth one more remark. Since
\( \partial_\tau = \partial_t - \lambda a_i \partial_{\ph_i} \), the energy
conjugate to $\partial_\tau$ and the energy conjugate to $\partial_t$ differ
by \( \lambda a_i L_i \), so that the quantity
\begin{equation} \label{eq:Ecal}
  \Ecal := E - \lambda a_i L_i = E - \lambda\,( a L_1 + b L_2 )
\end{equation}
introduced in \cite{Sarioglu:2026fkx} as the co-rotating energy, and carried
there through every quadrature, is nothing other than the conserved energy
measured in the non-rotating frame of \cite{Chong:2005hr}. That is the reason
it, and not $E$, is the combination that keeps appearing.

\subsubsection*{The solution in the frame of \texorpdfstring{\cite{Sarioglu:2026fkx}}{paper I}}

Under \eqref{eq:frame} the bracket common to \eqref{eq:cclp} and
\eqref{eq:gauge} collapses,
\begin{equation} \label{eq:bracket}
  \frac{\Dth\,\dd t}{\Xia\Xib} - \om
  \;=\; \dd\tau - \sum_{i=1}^{2}\frac{a_i\mu_i^{2}\,\dd\ph_i}{\Xii}
  \;=:\; \kf \,,
\end{equation}
because the coefficient of $\dd\tau$ is
\( \sum_i \mu_i^{2}(1+\lambda a_i^{2})/\Xii = \sum_i \mu_i^{2} = 1 \). The
one-form $\kf$ of \eqref{eq:bracket} is thus the same object in both frames,
and in the frame of \cite{Sarioglu:2026fkx} it is precisely the one-form
that appears squared in Eq.~(1) of that paper. The gauge potential
\eqref{eq:gauge} is accordingly the same one-form in both frames too,
\begin{equation} \label{eq:gaugek}
  A = \frac{\sqrt{3}\,q}{\rhs}\,\kf \,,
\end{equation}
which is the form of it used from here on. The second one-form
acquires one extra term,
\begin{equation} \label{eq:nuI}
  \nf = b\,\mu_1^{2}\,\dd\ph_1 + a\,\mu_2^{2}\,\dd\ph_2
        - \lambda a b \,\dd\tau \,,
\end{equation}
and the solution \eqref{eq:cclp} becomes
\begin{equation} \label{eq:ds2I}
  \dd s^{2} = -W \Xir \,\dd\tau^{2}
     + \frac{\rhs\, \dd r^{2}}{\Dr}
     + \frac{\rhs\,\dd\theta^{2}}{\Dth}
     + \sum_{i=1}^{2} \frac{\Ri\,\mu_i^{2}}{\Xii}\,
       \bigl( \dd\ph_i - \lambda a_i \,\dd\tau \bigr)^{2}
     + \frac{f}{\rhf}\,\kf^{2}
     - \frac{2q}{\rhs}\,\kf\,\nf \,,
\end{equation}
with $A$ as in \eqref{eq:gaugek}. Comparison with Eq.~(1) of
\cite{Sarioglu:2026fkx} is now immediate: \eqref{eq:ds2I} is that equation with
\( V - 2M \) replaced by $\Dr$ in the radial term, with the Kerr--Schild
coefficient \( 2M/\rhs \) replaced by \( f/\rhf \), and with the single
cross term \( -2q\,\kf\nf/\rhs \) added. Setting $q=0$ sends
\( f \to 2M\rhs \) and \( \Dr \to V-2M \), and \eqref{eq:ds2I} becomes Eq.~(1)
of \cite{Sarioglu:2026fkx} identically, in all fifteen independent components.

\subsection{The inverse metric}\label{sec:inverse}

What the Hamilton--Jacobi equation of Sec.~\ref{sec:hj} needs is
$g^{\mu\nu}$, in a form in which its $r$ and its $\theta$ dependence can be
told apart. The route to it is visible in \eqref{eq:ds2I}. Both of the terms
carrying $M$ and $q$ are built from the two one-forms $\kf$ and $\nf$, so that
the metric is a \emph{rank-two} deformation
\begin{equation} \label{eq:ranktwo}
  g_{\mu\nu} = \gh_{\mu\nu}
               + \frac{f}{\rhf}\, \kf_\mu \kf_\nu
               - \frac{q}{\rhs}\,\bigl( \kf_\mu \nf_\nu + \nf_\mu \kf_\nu \bigr)
\end{equation}
of a seed $\gh_{\mu\nu}$ that is diagonal in the coordinates of
\cite{Chong:2005hr},
\begin{equation} \label{eq:seed}
  \gh_{\mu\nu}\,\dd x^{\mu}\dd x^{\nu}
  = -\,W \Xir\,\dd t^{2}
    + \frac{\rhs\,\dd r^{2}}{\Dr}
    + \frac{\rhs\,\dd\theta^{2}}{\Dth}
    + \sum_{i=1}^{2} \frac{\Ri\,\mu_i^{2}}{\Xii}\,
      \bigl( \dd\ph_i^{\,(0)} \bigr)^{2} \,,
\end{equation}
where \( \ph_1^{\,(0)} = \phi \) and \( \ph_2^{\,(0)} = \psi \) are the
azimuthal angles of \cite{Chong:2005hr}. At $q=0$ the deformation
\eqref{eq:ranktwo} is of rank one, and inverting a rank-one deformation
produces the single scalar $\kap$ of \cite{Sarioglu:2026fkx}. At $q \neq 0$ it
is of rank two, and what replaces that scalar is the inverse of a
$2\times2$ matrix.

Everything then follows from three inner products taken in the seed. Writing
\( x \cdot y := \gh^{\mu\nu}x_\mu y_\nu \), a direct computation gives
\begin{equation} \label{eq:ips}
  \kf \cdot \kf = -\frac{\rhs}{V} \,, \qquad
  \kf \cdot \nf = -\frac{ab\,\rhs}{R_1 R_2} \,, \qquad
  \nf \cdot \nf = \frac{\chit}{r^{2}}
     - \frac{a^{2}b^{2}\,\Xir\,\rhs}{r^{2}R_1 R_2} \,.
\end{equation}
The first of these is the identity behind the uncharged calculation. The
other two are new, and the pair is more useful after one orthogonalization:
the combination
\begin{equation} \label{eq:ntilde}
  \widetilde{\nf} := \nf - \frac{ab\,\Xir}{r^{2}}\,\kf
  \qquad \mbox{satisfies} \qquad
  \kf \cdot \widetilde{\nf} = 0 \,, \qquad
  \widetilde{\nf} \cdot \widetilde{\nf} = \frac{\chit}{r^{2}} \,,
\end{equation}
as follows from \eqref{eq:ips} and \( \lambda + \Xir/r^{2} = 1/r^{2} \).
Raising the two one-forms with the seed, and using
\( r^{2}\Xii + a_i^{2}\Xir = \Ri \), gives two vector fields of a simplicity
that the one-forms do not advertise:
\begin{equation} \label{eq:ellnu}
  \lv := -\gh^{\mu\nu}\kf_\nu\,\partial_\mu
       = \frac{\partial_t}{\Xir}
         + \frac{a\,\partial_\phi}{r^{2}+a^{2}}
         + \frac{b\,\partial_\psi}{r^{2}+b^{2}} \,,
  \qquad
  \nv := r^{2}\,\gh^{\mu\nu}\widetilde{\nf}_\nu\,\partial_\mu
       = ab\,\partial_t + b\,\partial_\phi + a\,\partial_\psi \,.
\end{equation}
The second is a constant-coefficient combination of the three commuting
Killing vectors, hence itself a Killing vector, and its norm in the full
metric \eqref{eq:cclp},
\begin{equation} \label{eq:nnorm}
  g_{\mu\nu}\nv^{\mu}\nv^{\nu} = r^{2}\chit
  = r^{2}\bigl( a^{2}\cos^{2}\theta + b^{2}\sin^{2}\theta \bigr) ,
\end{equation}
carries neither $M$ nor $q$.

With \( \lv \) and \( \nv \) in hand the inversion of \eqref{eq:ranktwo} is a
two-by-two exercise. Its outcome is that the whole charge dependence of the
inverse metric is carried by the single vector field
\begin{equation} \label{eq:lhat}
\begin{split}
  \lch &:= V \lv + \frac{q}{r^{2}}\,\nv \,,
  \qquad \mbox{that is,} \\[4pt]
  r^{2}\,\lch &= (R_1 R_2 + abq)\,\partial_t
               + (a\Xir R_2 + bq)\,\partial_\phi
               + (b\Xir R_1 + aq)\,\partial_\psi \,,
\end{split}
\end{equation}
and that the inverse metric is\footnote{The inverse metric of
\eqref{eq:cclp} has been given before, in Eq.~(6) of \cite{Davis:2005ys},
which lists \( \rhs\,g^{\mu\nu} \) in the coordinates of
\cite{Chong:2005hr} and agrees with \eqref{eq:inv}.}
\begin{equation} \label{eq:inv}
  g^{\mu\nu} = \gh^{\mu\nu}
               + \frac{V}{\rhs}\,\lv^{\mu}\lv^{\nu}
               - \frac{\lch^{\mu}\lch^{\nu}}{\rhs\,\Dr} \,.
\end{equation}

The vector field \( \lch \) is not an artifact of the algebra. Factoring
\eqref{eq:lhat} as
\begin{equation} \label{eq:horizon}
\begin{split}
  r^{2}\,\lch &= (R_1 R_2 + abq)
                \bigl[ \partial_t + \Omega_a(r)\,\partial_\phi
                                  + \Omega_b(r)\,\partial_\psi \bigr] , \\[4pt]
  \Omega_a(r) &:= \frac{a\Xir R_2 + bq}{R_1 R_2 + abq} \,,
  \qquad
  \Omega_b(r) := \frac{b\Xir R_1 + aq}{R_1 R_2 + abq} \,,
\end{split}
\end{equation}
one recognizes in $\Omega_a$ and $\Omega_b$ the angular velocities of
Eq.~(7) of \cite{Chong:2005hr}, there evaluated at the horizon and here left
as functions of $r$. On \( r = r_+ \), the largest root of $\Dr$, the field
\( \lch \) is therefore proportional to the null generator of the Killing
horizon, the vector called $\ell$ in Eq.~(6) of \cite{Chong:2005hr}. That it
is null there is visible in the norm,
\begin{equation} \label{eq:lchnorm}
  g_{\mu\nu}\,\lch^{\mu}\lch^{\nu} = -\,\rhs\,\Dr \,,
\end{equation}
so that the last term of \eqref{eq:inv} is \( \lch^{\mu}\lch^{\nu} \)
divided by its own norm. The apparent divergence of \eqref{eq:inv} at
\( \Dr = 0 \) is thus the familiar one of Boyer--Lindquist coordinates at the
horizon, and nothing more.
In the frame \eqref{eq:frame} the three ingredients
of \eqref{eq:inv} read
\begin{subequations} \label{eq:invI}
\begin{equation} \label{eq:seedI}
\begin{split}
  \gh^{rr} &= \frac{\Dr}{\rhs} \,, \qquad
  \gh^{\theta\theta} = \frac{\Dth}{\rhs} \,, \qquad
  \gh^{\tau\tau} = -\frac{1}{W\Xir} \,, \\[4pt]
  \gh^{\tau\ph_i} &= \lambda a_i\, \gh^{\tau\tau} \,, \qquad
  \gh^{\ph_i\ph_j}
    = \lambda^{2}a_i a_j\, \gh^{\tau\tau}
      + \frac{\Xii\,\delta^{ij}}{\Ri\,\mu_i^{2}} \,,
\end{split}
\end{equation}
\begin{equation} \label{eq:ellnuI}
  \lv = \frac{1}{\Xir}
         \left( \partial_\tau
                + \sum_{i=1}^{2}\frac{a_i \Xii}{\Ri}\,\partial_{\ph_i} \right) ,
  \qquad
  \nv = a_1 a_2\, \partial_\tau
        + \sum_{i=1}^{2} a_j \Xii\, \partial_{\ph_i} \Big|_{j \neq i} \,,
\end{equation}
\begin{equation} \label{eq:lhatI}
  r^{2}\,\lch = (R_1 R_2 + a_1 a_2 q)\,\partial_\tau
               + \sum_{i=1}^{2} \Xii \,(a_i \Rj + a_j q)\,\partial_{\ph_i}
               \Big|_{j \neq i} \,.
\end{equation}
\end{subequations}
One check is worth recording. At $q=0$ one has
\( \lch \to V\lv \), and \eqref{eq:inv} collapses to
\begin{equation} \label{eq:q0}
  g^{\mu\nu} \;\longrightarrow\; \gh^{\mu\nu} - \kap\, \lv^{\mu}\lv^{\nu} \,,
  \qquad
  \kap = \frac{V(V-\Dr)}{\rhs\,\Dr} \;\longrightarrow\; \frac{2MV}{\rhs\,(V-2M)} \,,
\end{equation}
which is Eq.~(12) of \cite{Sarioglu:2026fkx}, component by component, with the
$\kap$ defined there.

The form \eqref{eq:inv} also makes the separability of Sec.~\ref{sec:hj}
manifest. The vector fields \( \lv \) and \( \lch \), and the scalars $V$ and
$\Dr$, depend on $r$ alone, so the last two terms of \eqref{eq:inv} contribute
to \( \rhs\, g^{\mu\nu} \) a function of $r$ and nothing else. Of the seed,
\( \rhs\,\gh^{rr} = \Dr \) and \( \rhs\,\gh^{\theta\theta} = \Dth \) are
already split, and the only components that are not are
\( \rhs\,\gh^{\tau\tau} \) and the \( \delta^{ij} \) part of
\( \rhs\,\gh^{\ph_i\ph_j} \). These are split by two identities of
\cite{Sarioglu:2026fkx}, its Eq.~(22) and its Eq.~(23) with the factors
$L_i^{2}$ removed,
\begin{equation} \label{eq:ids}
  \frac{\rhs}{W\Xir} = \Xia\Xib \left[ \frac{r^{2}}{\Xir} + \frac{\chit}{\Dth} \right] ,
  \qquad
  \sum_{i=1}^{2} \frac{\Xii\,\rhs}{\mu_i^{2}\Ri}
  = \sum_{i=1}^{2} \frac{\Xii}{\mu_i^{2}}
    + \frac{\Xia\,(b^{2}-a^{2})}{R_1}
    + \frac{\Xib\,(a^{2}-b^{2})}{R_2} \,,
\end{equation}
neither of which involves the charge. Every component of
\( \rhs\,g^{\mu\nu} \) is therefore a function of $r$ plus a function of
$\theta$, which is the structural feature Sec.~\ref{sec:hj} exploits.

\section{Separability of the Hamilton--Jacobi equation}\label{sec:hj}

The spacetime \eqref{eq:cclp} carries a gauge field as well as a metric, so
its natural test body is a charged one. From here on we therefore study the
orbits of a particle of charge-to-mass ratio $e$, and the uncharged geodesics
are recovered at every step as the case \( e = 0 \). For \( e \neq 0 \) the
worldlines are not geodesics of \eqref{eq:cclp} but solutions of the Lorentz
force equation, and we use the word orbit for both.

For the uncharged geodesics the Hamilton--Jacobi equation is known to
separate \cite{Davis:2005ys}, and for a charged particle its separation on
the full solution was established in \cite{Wu:2009ug}, together with that of
the charged Klein--Gordon equation. In the asymptotically flat member of the
family the rank-two Killing tensor still yields a constant of motion once the
particle carries charge, with terms linear and quadratic in the potential
added to it, and the four constants so obtained Poisson commute
\cite{Igata:2010ny}. We carry the separation out here in the conventions of
\cite{Sarioglu:2026fkx}, which is the form the orbits need. It is easy: the
gauge potential
\eqref{eq:gauge} enters the constraint only through terms that depend on $r$
alone, so the polar sector never sees the charge, and $e$ reaches the radial
sector as a single constant shift of one bracket. Nothing in the uncharged
separation has to be redone.

The route is the one taken in \cite{Sarioglu:2026fkx}, followed closely enough
that only the new ingredient needs writing out. Section~\ref{sec:setup}
fixes the setup and the generating function, and
Sec.~\ref{sec:identities} collects the identities and isolates the shift.

\subsection{Setup and the generating function}\label{sec:setup}

Let $l$ be the parameter along the orbit, proper time when \( \eps = -1 \)
and any affine parameter when \( \eps = 0 \), and set
\begin{equation} \label{eq:pdown}
  p_{\mu} = g_{\mu\nu}\frac{\dd x^{\nu}}{\dd l} + e\,A_{\mu} \,,
  \qquad
  g_{\mu\nu}\frac{\dd x^{\mu}}{\dd l}\frac{\dd x^{\nu}}{\dd l} = \eps \,,
  \qquad
  \eps = \begin{cases} -1 & \mbox{timelike,} \\[2pt]
                       \phantom{-}0 & \mbox{null,} \end{cases}
\end{equation}
with $e=0$ understood whenever $\eps = 0$. The Hamiltonian is then
\begin{equation} \label{eq:Ham}
  H = \frac{1}{2}\, g^{\mu\nu}
      \bigl( p_{\mu} - e A_{\mu} \bigr)\bigl( p_{\nu} - e A_{\nu} \bigr)
    = \frac{\eps}{2} \,.
\end{equation}
The sign of $e$ is fixed by \eqref{eq:pdown} and the gauge potential
\eqref{eq:gaugek} together. The latter is the potential of
\cite{Chong:2005hr}, whose \( A_\tau = \sqrt{3}\,q/\rhs \) is positive for
\( q > 0 \). With the coupling \( p_\mu - eA_\mu \) of \eqref{eq:Ham} this
makes \( eq > 0 \) the attractive case, in which the electrostatic force adds
to the gravitational one, and \( eq < 0 \) the repulsive one. Like charges
repel, so a particle whose charge has the same sign as the black hole's is
the case \( eq < 0 \).

Both \eqref{eq:ds2I} and \eqref{eq:gaugek} are independent of
$\tau$ and of the $\ph_i$, so the three momenta conjugate to them are
conserved and the generating function of \cite{Sarioglu:2026fkx} is inherited
without change,
\begin{equation} \label{eq:Ssol}
  S = -\frac{1}{2}\,\eps\, l - E \tau + \sum_{i=1}^{2} L_i \ph_i + F(r,\theta)
  \,,
  \qquad
  p_{\mu} = \bigl( -E,\; \partial_r F,\; \partial_\theta F,\; L_1,\; L_2
            \bigr) ,
\end{equation}
with the five constants \( P_{\mu} = (\eps, E, L_1, L_2, K) \) and $K$ the
separation constant. The canonical transformation behind \eqref{eq:Ssol} is
given in Sec.~III\,A of \cite{Sarioglu:2026fkx}.

What separates is \eqref{eq:Ham} multiplied through by $2\rhs$, so we name
that combination once and work with it throughout,
\begin{equation} \label{eq:Ycal}
  \Ycal := \rhs \left[ g^{\mu\nu}
            \bigl( p_{\mu} - e A_{\mu} \bigr)
            \bigl( p_{\nu} - e A_{\nu} \bigr) - \eps \right] = 0 \,.
\end{equation}
Separability is then the statement that $\Ycal$ splits as a function of $r$
plus a function of $\theta$.

\subsection{The identities}\label{sec:identities}

The splitting of \( F(r,\theta) \) into \( S_r(r) + S_\theta(\theta) \) rests
on the two identities \eqref{eq:ids}, which carry no charge. With them, and with the choice of
splitting made there rather than the one that moves the constant
\( \Xia\Xib/\lambda \) into the radial half, every equation stays regular as
\( \lambda \to 0 \).

What is new is the gauge potential, and it is governed by one further pair of
identities. Contracting \eqref{eq:inv} with $\kf$ and using
\( \lv^{\mu}\kf_{\mu} = \rhs/V \) together with \( \nv^{\mu}\kf_{\mu} = 0 \)
gives
\begin{equation} \label{eq:kraised}
  g^{\mu\nu}\kf_{\nu} = -\,\frac{\lch^{\mu}}{\Dr} \,,
  \qquad
  g^{\mu\nu}\kf_{\mu}\kf_{\nu} = -\,\frac{\rhs}{\Dr} \,.
\end{equation}
By \eqref{eq:gaugek}, the two terms that the
potential contributes to $\Ycal$ are therefore
\begin{equation} \label{eq:emterms}
  \rhs\, g^{\mu\nu}A_{\mu}p_{\nu} = \frac{\sqrt{3}\,q\,\Pcal}{\Dr} \,,
  \qquad
  \rhs\, g^{\mu\nu}A_{\mu}A_{\nu} = -\,\frac{3q^{2}}{\Dr} \,,
  \qquad
  \Pcal := -\,\lch^{\mu}p_{\mu} \,,
\end{equation}
both functions of $r$ alone. The bracket $\Pcal$ is already present at
$e=0$, where the last term of \eqref{eq:inv} contributes \( -\Pcal^{2}/\Dr \)
to $\Ycal$, and the three terms combine into a square,
\begin{equation} \label{eq:shift}
  -\frac{\Pcal^{2}}{\Dr}
  - \frac{2\sqrt{3}\,e\,q\,\Pcal}{\Dr}
  - \frac{3e^{2}q^{2}}{\Dr}
  = -\,\frac{\bigl( \Pcal + \sqrt{3}\,e\,q \bigr)^{2}}{\Dr} \,.
\end{equation}
The whole effect of the particle's charge is thus the replacement
\begin{equation} \label{eq:Pshift}
  \Pcal \;\longrightarrow\; \Pcal + \sqrt{3}\,e\,q \,,
  \qquad
  r^{2}\,\Pcal = (R_1 R_2 + a_1 a_2 q)\,E
                 - \sum_{i=1}^{2} \Xii\,(a_i \Rj + a_j q)\, L_i
                 \Big|_{j \neq i} \,,
\end{equation}
applied to the constraint at $e=0$. Nothing else in the separation is
touched: the polar sector, the separation constant and the identities
\eqref{eq:ids} are all independent of $e$.

\subsection{The separated equations}\label{sec:separated}

Two brackets carry the whole of the dynamics, and the first of them is not
new. It is the function of $r$ introduced in Eq.~(27) of
\cite{Sarioglu:2026fkx}, which in the present notation is the vector field
\eqref{eq:ellnu} contracted with the momentum,
\begin{equation} \label{eq:Psi}
  \Psi(r) := \frac{\Ecal}{\Xir} - \sum_{i=1}^{2}\frac{a_i L_i}{\Ri}
           = -\,\lv^{\mu}p_{\mu} \,.
\end{equation}
The second belongs to the charge. Because $\nv$ of \eqref{eq:ellnu} is a
Killing vector with constant coefficients, the quantity
\begin{equation} \label{eq:Ncal}
  \Ncal := \nv^{\mu}p_{\mu}
         = -\,a_1 a_2 E + \sum_{i=1}^{2} a_j \Xii L_i \Big|_{j \neq i}
\end{equation}
is a constant along the orbit, and the bracket of \eqref{eq:Pshift} is
\begin{equation} \label{eq:Psq}
  \Psq := \Pcal + \sqrt{3}\,e\,q
        = V\Psi - \frac{q\,\Ncal}{r^{2}} + \sqrt{3}\,e\,q \,.
\end{equation}
At $q=0$ this collapses to $V\Psi$ whatever $e$ may be, as it must: with no
charge on the black hole there is no field for the particle to respond to.

Writing $\Ycal$ of \eqref{eq:Ycal} out with \eqref{eq:inv} and splitting it
with \eqref{eq:ids} now gives the two ordinary differential equations. The
polar one is
\begin{equation} \label{eq:theta-eq}
  \Dth \left(\frac{\dd S_\theta}{\dd \theta}\right)^{\!2}
  - \left( \eps + \frac{\Xia\Xib\,\Ecal^{2}}{\Dth} \right) \chit
  + \frac{\Xia L_1^{2}}{\sin^{2}\theta}
  + \frac{\Xib L_2^{2}}{\cos^{2}\theta}
  = K \,,
\end{equation}
with $K$ the separation constant, and the radial one is
\begin{equation} \label{eq:r-eq}
  \Dr\left(\frac{\dd S_r}{\dd r}\right)^{\!2}
  + \widetilde{V}(r; E, L_i, \eps, e) = -K \,,
\end{equation}
with the effective potential
\begin{equation} \label{eq:Vtilde}
  \widetilde{V}(r)
  = -\left( \eps + \frac{\Xia\Xib\, \Ecal^{2}}{\Xir} \right) r^{2}
    + \frac{\Xia (b^{2}-a^{2}) L_1^{2}}{R_1}
    + \frac{\Xib (a^{2}-b^{2}) L_2^{2}}{R_2}
    + V\Psi^{2} - \frac{\Psq^{2}}{\Dr} \,,
\end{equation}
manifestly a function of $r$ alone.

Three things can be read off. The first is that the polar equation
\eqref{eq:theta-eq} contains neither $q$ nor $e$. It is Eq.~(28) of
\cite{Sarioglu:2026fkx} unchanged, so the polar sector of a charged particle on
the charged black hole is the polar sector of a neutral geodesic on the
uncharged one. Both charges live in $\widetilde{V}$, and inside
$\widetilde{V}$ they are confined to $\Dr$ and to $\Psq$.

The second is the normalization of $K$. The splitting used is
\eqref{eq:ids} rather than the one that carries $\Xia\Xib/\lambda$ into the
radial half, so neither \eqref{eq:theta-eq} nor \eqref{eq:r-eq} has a pole at
$\lambda = 0$. Nothing in them carries a $1/q$ either, so $q \to 0$ is as
harmless: there $\Psq \to V\Psi$ and $\Dr \to V - 2M$, and the last pair of
terms in \eqref{eq:Vtilde} becomes
\begin{equation} \label{eq:q0limit}
  V\Psi^{2} - \frac{V^{2}\Psi^{2}}{V-2M}
  = -\,\frac{2MV}{V-2M}\,\Psi^{2} = -\,\kah\,\Psi^{2} \,,
\end{equation}
with \( \kah := 2MV/(V-2M) \), the scalar of Eq.~(37) of
\cite{Sarioglu:2026fkx}. The right-hand side is the last term of its
Eq.~(30). The separation
constant therefore needs no shift in either limit. It is the $K$ of
\cite{Sarioglu:2026fkx} at $q=0$ and the Myers--Perry one at $\lambda=0$, with
no constant moved across in either case.

The third is that $\eps$ is carried throughout, so null geodesics are covered
by the same two equations with $\eps = 0$ and $e = 0$. What the shift
\eqref{eq:Pshift} does to the degree of the radial polynomial is taken up in
Sec.~\ref{sec:rescaled}.

\section{First-order form of the orbit equations}\label{sec:firstorder}

Turning the separated equations into a first-order system, decoupling the
radial from the polar motion by a change of parameter, and removing the
overall scale are carried out in Secs.~IV\,A--IV\,D of \cite{Sarioglu:2026fkx}.
The charge changes none of those steps, so we record only what it changes in
their outcome.

\subsection{First-order form and the Mino parameter}\label{sec:firstorderA}

Raising the index on \eqref{eq:pdown} gives
\( \dd x^{\mu}/\dd l = g^{\mu\nu}(p_{\nu} - e A_{\nu}) \), which turns each
component into a first-order equation. The radial and the polar ones close
among themselves,
\begin{equation} \label{eq:drdtheta}
  \rhs\,\frac{\dd r}{\dd l} = \pm\sqrt{\Rcal(r)} \,,
  \qquad
  \rhs\,\frac{\dd\theta}{\dd l} = \pm\sqrt{\Tcal(\theta)} \,,
\end{equation}
with
\begin{equation} \label{eq:RTdef}
\begin{split}
  \Rcal(r) &:= \Dr\,\bigl[\, -K - \widetilde{V}(r) \,\bigr] \,, \\[4pt]
  \Tcal(\theta) &:= \Dth
    \left[ K + \eps\,\chit
         - \frac{\Xia L_1^{2}}{\sin^{2}\theta}
         - \frac{\Xib L_2^{2}}{\cos^{2}\theta} \right]
       + \Xia\Xib\,\Ecal^{2}\,\chit \,,
\end{split}
\end{equation}
the two signs independent and flipping at the turning points. Here $\Tcal$ is
that of \cite{Sarioglu:2026fkx} unchanged, as it must be since
\eqref{eq:theta-eq} is, while $\Rcal$ differs from it only through $\Dr$ and
through the last pair of terms in \eqref{eq:Vtilde}.

For the three cyclic coordinates the gauge potential drops out altogether.
Contracting \eqref{eq:inv} with \( p - eA \) and using
\( \lv^{\mu}\kf_{\mu} = \rhs/V \) together with
\( \lch^{\mu}\kf_{\mu} = \rhs \),
\begin{equation} \label{eq:killingblock}
  \rhs\, g^{\mu\nu}\bigl( p_{\nu} - e A_{\nu} \bigr)
  = \rhs\, \gh^{\mu\nu}p_{\nu}
    - V\Psi\,\lv^{\mu}
    + \frac{\Psq\,\lch^{\mu}}{\Dr} \,,
  \qquad \mu = \tau,\ \ph_i \,,
\end{equation}
in which $A$ no longer appears and $e$ survives only inside $\Psq$.

It is worth setting \eqref{eq:killingblock} against Eqs.~(39) and (41) of
\cite{Sarioglu:2026fkx}. Their last terms are \( \kah\,\Psi/\Xir \) and
\( \kah\,a_i \Xii \Psi/(\Xir \Ri) \), which by \eqref{eq:ellnuI} are the
$\tau$ and $\ph_i$ components of the single vector
\( \kah\,\Psi\,\lv^{\mu} \). That one term is what the last two terms of
\eqref{eq:killingblock} replace. They collapse back to it at $q=0$, where
\( \lch \to V\lv \) and \( \Psq \to V\Psi \) while \( \Dr \to V-2M \), so
that
\begin{equation} \label{eq:kblockq0}
  -\,V\Psi\,\lv^{\mu} + \frac{\Psq\,\lch^{\mu}}{\Dr}
  \;\longrightarrow\;
  V\Psi \left( \frac{V}{V-2M} - 1 \right) \lv^{\mu}
  = \kah\,\Psi\,\lv^{\mu} \,,
\end{equation}
which is the cancellation of \eqref{eq:q0limit} again, with the overall
sign reversed.

The Mino parameter of \cite{Mino:2003yg}, \( \dd\zeta := \dd l/\rhs \),
removes the common factor in \eqref{eq:drdtheta} and decouples the two,
\begin{equation} \label{eq:mino}
  \frac{\dd r}{\dd\zeta} = \pm\sqrt{\Rcal(r)} \,,
  \qquad
  \frac{\dd\theta}{\dd\zeta} = \pm\sqrt{\Tcal(\theta)} \,,
\end{equation}
after which the remaining three coordinates follow by quadrature from
\eqref{eq:killingblock}, exactly as in Sec.~IV\,C of \cite{Sarioglu:2026fkx}.

\subsection{Dimensionless form and the two quartics}\label{sec:rescaled}

The rescaling of Sec.~IV\,D of \cite{Sarioglu:2026fkx} carries over with two
additions. Its dimensionless variables are used below without further
comment, i.e. \( r = r_0 \xi \), \( a_i = r_0 \alpha_i \),
\( \tau = r_0 T \), \( l = r_0 \eta \), \( \zeta = \gamma/r_0 \),
\( \lambda = \Lambda/r_0^{2} \), \( L_i = r_0 \ell_i \) and
\( K = r_0^{2}\Kcal \) with \( r_0 := \sqrt{2M} \), its Eqs.~(46), (48) and
(49), the barred structure functions \( \bar\chi \), \( \bar\rho^{2} \),
\( \bar R_i \) and \( \bar V \) of its Eq.~(51), and \( x := \xi^{2} \),
\( u := \cos^{2}\theta \) and \( \delta := \alpha^{2}-\beta^{2} \) of its
Eq.~(59). Both $\Ecal$ and $\Psi$ are dimensionless already and keep the
form \eqref{eq:Ecal} and \eqref{eq:Psi}.

The charge parameter $q$ has the dimensions of a squared length, like $M$,
while the charge-to-mass ratio $e$ is dimensionless already, so the
rescaling of \cite{Sarioglu:2026fkx} is supplemented by
\begin{equation} \label{eq:qdimless}
  q = r_0^{2}\,\Qcal \,,
\end{equation}
and $e$ unchanged. The system therefore depends on the ten dimensionless
parameters
\begin{equation} \label{eq:params}
  \bigl( \alpha,\ \beta,\ \Lambda,\ \Qcal,\ e; \ \
         E,\ \ell_1,\ \ell_2,\ \Kcal,\ \eps \bigr) ,
\end{equation}
two more than in \cite{Sarioglu:2026fkx}. Of the structure functions
only the cubic changes, and only by a constant,
\begin{equation} \label{eq:Dbar}
  \bar\Delta(x) := \Xir \bar R_1 \bar R_2 - x + \Qcal^{2} + 2\alpha\beta\Qcal
  \,.
\end{equation}
Writing
\( \bar\Psi_q := \bar V \Psi - \Qcal\,\bar\Ncal/x + \sqrt{3}\,e\,\Qcal \),
the pair \eqref{eq:mino} becomes
\begin{equation} \label{eq:PQode}
  \left( \frac{\dd x}{\dd\gamma} \right)^{\!2} = 4\,P(x) \,,
  \qquad
  \left( \frac{\dd u}{\dd\gamma} \right)^{\!2} = 4\,Q(u) \,,
\end{equation}
with $Q$ the polynomial of Eq.~(64) of \cite{Sarioglu:2026fkx} verbatim, since
\eqref{eq:theta-eq} carries no charge, and
\begin{equation} \label{eq:Pdef}
  P(x) = \bar\Delta(x)
     \left[ \eps x - \Kcal
          + \delta \left( \frac{\Xia \ell_1^{2}}{\bar R_1}
                        - \frac{\Xib \ell_2^{2}}{\bar R_2} \right)
          + \frac{\Xia\Xib\,\Ecal^{2}\,x}{\Xir}
          - \bar V \Psi^{2} \right]
     + x\,\bar\Psi_q^{\,2} \,.
\end{equation}
At $\Qcal = 0$ the last term and the last term of the bracket combine into
the \( \Xir \bar R_1 \bar R_2 \Psi^{2} \) of Eq.~(63) of
\cite{Sarioglu:2026fkx}.

Both polynomials are again \emph{quartic}. For $Q$ this is immediate, its
coefficients being Eqs.~(67a)--(67e) of \cite{Sarioglu:2026fkx} unchanged, with
\( q_4 = -\Lambda\delta^{2}\eps \). For $P$ the two charges reach only the
three lowest coefficients, and two constants carry them,
\begin{equation} \label{eq:NX}
  \bar\Ncal := -\alpha\beta\,\Ecal + \beta\ell_1 + \alpha\ell_2 \,,
  \qquad
  \Xcal := (\alpha^{2}+\beta^{2})\,\Ecal
         - \alpha\bigl( 1-\Lambda\beta^{2} \bigr)\ell_1
         - \beta\bigl( 1-\Lambda\alpha^{2} \bigr)\ell_2 \,,
\end{equation}
the first being \eqref{eq:Ncal} rescaled and the second its counterpart with
the two pairings interchanged. Both are written with $\Ecal$, as are the
coefficients \( p_k^{\,0} \) of \cite{Sarioglu:2026fkx}, its
Eqs.~(66a)--(66e), and \eqref{eq:pcorr} below. The energy $E$
of \eqref{eq:Ncal} has been eliminated by \eqref{eq:Ecal}, which in the
rescaled variables reads \( E = \Ecal + \Lambda(\alpha\ell_1 + \beta\ell_2) \).
With \( c := \Qcal^{2} + 2\alpha\beta\Qcal \),
\begin{subequations} \label{eq:pcorr}
\begin{align}
  p_4 &= p_4^{\,0} = -\Lambda\eps \,, \qquad p_3 = p_3^{\,0} \,,
  \label{eq:p43}\\[4pt]
  p_2 &= p_2^{\,0}
       + 2\sqrt{3}\,e\,\Qcal\,\bigl[ \Ecal + \Lambda(\alpha\ell_1 + \beta\ell_2) \bigr] \,,
  \label{eq:p2c}\\[4pt]
  p_1 &= p_1^{\,0} + \eps\,c + 3e^{2}\Qcal^{2}
       - 2\Qcal\Bigl\{ \bigl[ \Ecal + \Lambda(\alpha\ell_1 + \beta\ell_2) \bigr]\bar\Ncal
                     - \sqrt{3}\,e\,\Xcal \Bigr\} \,,
  \label{eq:p1c}\\[4pt]
  p_0 &= p_0^{\,0}
       + c\Bigl\{ -\Kcal - (\alpha^{2}+\beta^{2})\,\Ecal^{2}
                 + 2\Ecal\,(\alpha\ell_1 + \beta\ell_2)
                 + \Lambda\bigl[ (\alpha\ell_1 + \beta\ell_2)^{2}
                                 - \alpha^{2}\beta^{2}\Ecal^{2} \bigr] \Bigr\}
       \nonumber\\[2pt]
      &\quad - \sqrt{3}\,e\,\bar\Ncal\,\bigl( c + \Qcal^{2} \bigr)
       - 2\Qcal\,\bar\Ncal\,\Xcal \,.
  \label{eq:p0c}
\end{align}
\end{subequations}

Equation \eqref{eq:p43} is the point of this section. Neither charge
touches the leading coefficient, so both polynomials remain quartic for a
charged particle on a charged black hole, and the Biermann--Weierstrass
construction of Sec.~V in \cite{Sarioglu:2026fkx} applies to the charged
problem exactly as it stands. In four dimensions the corresponding polynomial
of a massive particle is of degree six once the cosmological constant is
present, and the charge does not lower it.
That contrast is taken up in Sec.~\ref{sec:d4}.

\section{Closed-form solution in terms of Weierstrass functions}\label{sec:bw}

Section~V of \cite{Sarioglu:2026fkx} integrates a system of the form
\eqref{eq:PQode} in closed form. The construction there uses nothing about
$P$ and $Q$ beyond their being quartics with real coefficients, which by
\eqref{eq:p43} they still are, so it applies here as it stands. This
section records only where the two charges enter. They enter in three
places, i.e. through the coefficients $p_k$ of \eqref{eq:pcorr}, through
the constant added to $\bar\Delta$ in \eqref{eq:Dbar}, and through a single
factor $\bar\Psi_q$ in the residues of the three quadratures. Throughout, \( \gamma = r_0\zeta \) is the dimensionless Mino parameter of
\eqref{eq:PQode}, with \( r_0 := \sqrt{2M} \), and $\gamma_0$ is its value at
the point where the orbit is started, so that
\( z := \gamma - \gamma_0 \). The barred quantities are the ones listed
in Sec.~\ref{sec:rescaled}.

\subsection{The theorem and the invariants}\label{sec:bwthm}

Both of the equations \eqref{eq:PQode} are of the form
\begin{equation} \label{eq:bwform}
  \left( \frac{\dd y}{\dd z} \right)^{\!2} = f(y) \,, \qquad y(0) = y_0 \,,
\end{equation}
with $f$ a quartic, namely $y = x$ and $f = 4P$ in the radial sector and
$y = u$ and $f = 4Q$ in the polar one. Writing
\( f(y) = a_0y^{4} + 4a_1y^{3} + 6a_2y^{2} + 4a_3y + a_4 \) and setting
\begin{equation} \label{eq:g2g3}
  g_2 := a_0a_4 - 4a_1a_3 + 3a_2^{2} \,, \qquad
  g_3 := a_0a_2a_4 + 2a_1a_2a_3 - a_2^{3} - a_0a_3^{2} - a_1^{2}a_4 \,,
\end{equation}
the theorem of Biermann and Weierstrass
\cite{Biermann:1865,WhittakerWatson,Greenhill:1892}, in the form quoted as
Eq.~(75) of \cite{Sarioglu:2026fkx}, gives
\begin{equation} \label{eq:bw}
  y(z) = y_0
    + \frac{ -\,s\,\wp'(z)
           + \dfrac{1}{2}f'(y_0)
             \left[\, \wp(z) - \dfrac{1}{24}f''(y_0) \,\right]
           + \dfrac{1}{24}\, f(y_0)\, f'''(y_0) }
           { 2\left[\, \wp(z) - \dfrac{1}{24}f''(y_0) \,\right]^{2}
           - \dfrac{1}{48}\, f(y_0)\, f^{(4)}(y_0) } \,,
\end{equation}
where \( \wp(z) := \wp(z;g_2,g_3) \) and $s$ is either square root of
$f(y_0)$. The initial point $y_0$ is an arbitrary point of the orbit and
need not be a zero of $f$. Equation~\eqref{eq:bw} is manifestly real
whatever the root structure of $f$, and neither \eqref{eq:g2g3} nor
\eqref{eq:bw} divides by $a_0$. These three properties are what make \eqref{eq:bw} the
right tool, and they are discussed in Sec.~V\,A of \cite{Sarioglu:2026fkx}.

Matching $4P$ against the normalization above gives \( a_0 = 4p_4 \),
\( a_1 = p_3 \), \( a_2 = 2p_2/3 \), \( a_3 = p_1 \) and \( a_4 = 4p_0 \),
whence the radial invariants
\begin{equation} \label{eq:ginv}
\begin{split}
  g_2^{(r)} &= \frac{4}{3}\,\mathcal{I}[P] \,, \qquad\qquad
  g_3^{(r)} = \frac{4}{27}\,\mathcal{J}[P] \,, \\[4pt]
  \mathcal{I}[P] &:= p_2^{2} - 3p_1p_3 + 12p_0p_4 \,, \\[2pt]
  \mathcal{J}[P] &:= 72p_0p_2p_4 + 9p_1p_2p_3 - 27p_1^{2}p_4
                    - 27p_0p_3^{2} - 2p_2^{3} \,,
\end{split}
\end{equation}
and \( g_2^{(\theta)}, g_3^{(\theta)} \) by the same expressions with the
$q_k$. The charges reach the radial invariants only through
\eqref{eq:pcorr}, and the polar ones not at all.

\subsection{The radial solution}\label{sec:radialsol}

Taking $y = x$ and $f = 4P$ in \eqref{eq:bwform}--\eqref{eq:bw}, and
abbreviating
\( \wp_{\!*}^{(r)}(z) := \wp\bigl(z; g_2^{(r)}, g_3^{(r)}\bigr)
   - P''(x_0)/6 \),
\begin{equation} \label{eq:xsol}
  x(\gamma) = x_0
  + \frac{ P'(x_0)\,\wp_{\!*}^{(r)}(z)
         \;-\; s_r \sqrt{P(x_0)}\;
               \wp'\bigl( z; g_2^{(r)}, g_3^{(r)} \bigr)
         \;+\; 2\,P(x_0)\,\bigl( p_3 + 4p_4 x_0 \bigr) }
         { \bigl[ \wp_{\!*}^{(r)}(z) \bigr]^{2} \;-\; 4\,p_4\,P(x_0) } \,,
\end{equation}
with \( s_r = \pm 1 \) the sign of \( \dd\xi/\dd\gamma \) at $\gamma_0$ and
\( r(\gamma) = r_0\sqrt{x(\gamma)} \) wherever \( x \geq 0 \). This is
Eq.~(81) of \cite{Sarioglu:2026fkx} with the coefficients \eqref{eq:pcorr} in
place of its own. If the starting point is a radial turning point the square
root and the last term of the numerator both drop out, leaving
\( x = x_0 + P'(x_0)/\wp_{\!*}^{(r)}(z) \). As with Eq.~(81) of
\cite{Sarioglu:2026fkx}, $x(\gamma)$ is an elliptic function of the Mino
parameter, and nothing in it degenerates when $p_4$ vanishes. The starting
point $x_0$ is any point of the orbit, not necessarily a turning point, so no
turning point has to be located first.

As in Sec.~V\,B of \cite{Sarioglu:2026fkx}, the radial range of an orbit
nevertheless ends at a zero of $P$. The orbit turns there if the zero is simple
and lies off the singular surface, and approaches it as
\( \gamma \to \pm\infty \), or stays at it, if it is multiple. The
argument carries over with one change. By \eqref{eq:Dbar},
\( \bar\Delta(0) = (\alpha\beta+\Qcal)^{2} \), so for
\( \alpha\beta + \Qcal \neq 0 \) the metric written in $x$ is regular at
$x = 0$. For \( \alpha\beta + \Qcal = 0 \) the zero $x = 0$ of $\bar\Delta$ is
the edge of the chart instead, as for \( \alpha\beta = 0 \) in
\cite{Sarioglu:2026fkx}, and the radial range can end there. An orbit may
otherwise continue to negative $x$, down to the curvature
singularity \( \bar\rho^{2} = x + \bar\chi = 0 \), where
\( \bar\chi = \alpha^{2}u + \beta^{2}(1-u) \). What changes is the value of
$P$ on that surface. From \eqref{eq:Pdef} and Eq.~(64) of
\cite{Sarioglu:2026fkx} one finds, identically in $u$,
\begin{equation*}
  P(-\bar\chi)
  = -\,\frac{\bar\Delta(-\bar\chi)\,\bigl[\, \bar\chi\,Q(u) + B^{2} \,\bigr]}
            {\bar\chi\,\Dth\,u(1-u)}
    - \frac{\bigl[\, \Qcal\,\bigl( \bar\Ncal + \sqrt{3}\,e\,\bar\chi \bigr)
            + \delta B \,\bigr]^{2}}{\bar\chi} \,,
\end{equation*}
where \( B := \delta\,u(1-u)\,\Ecal
          - \Dth\bigl[ \alpha\ell_1 u - \beta\ell_2\,(1-u) \bigr] \), and
$\bar\chi$ and $\Dth$ are evaluated at $u$. At \( \Qcal = 0 \) this is the
identity used in \cite{Sarioglu:2026fkx}. The singular surface lies between
\( x = -\alpha^{2} \) and \( x = -\beta^{2} \), where $\bar\Delta$ equals
\( (\alpha\beta+\Qcal)^{2} + \alpha^{2}(1-\beta^{2}) \) and
\( (\alpha\beta+\Qcal)^{2} + \beta^{2}(1-\alpha^{2}) \). Since
\( \Lambda \leq 0 \), one has \( \bar\Delta(x) \geq x^{2}
+ (\alpha^{2}+\beta^{2}-1)\,x + (\alpha\beta+\Qcal)^{2} \) for \( x > 0 \),
so a horizon requires \( \alpha^{2} + \beta^{2} < 1 \). On every black hole
both values are therefore positive, unless \( \Qcal = \alpha\beta = 0 \), the
case settled in \cite{Sarioglu:2026fkx}. On a black hole, moreover, at most
one zero of $\bar\Delta$ is negative, and it is simple, so it cannot lie
between two points at which \( \bar\Delta > 0 \). Hence
\( \bar\Delta(-\bar\chi) > 0 \) for \( 0 < u < 1 \). On a rotating black hole
$\bar\chi$ is positive there too, so \( P(-\bar\chi) < 0 \) wherever
\( Q(u) > 0 \). The rest of the argument of \cite{Sarioglu:2026fkx} goes
through unchanged.
The zero that ends the radial range can lie on the singular surface only at an
end $u_s$ of the polar range, a frozen angle included, at which $B$ and
\( \Qcal\,(\bar\Ncal + \sqrt{3}\,e\,\bar\chi) \) vanish as well. At the axes
the statement holds for the limit of the whole quotient. The orbit then
reaches the singularity only if its radial and polar motions arrive there
together, as in \cite{Sarioglu:2026fkx}. The charges thus add a condition for
reaching the singularity and remove none.

\subsection{The polar solution}\label{sec:polarsol}

Neither charge appears in the polar sector. Equation \eqref{eq:theta-eq}
carries no $q$ and no $e$, its polynomial $Q$ is that of
\cite{Sarioglu:2026fkx} verbatim, and so therefore is its solution:
$u(\gamma)$ is Eq.~(88) of \cite{Sarioglu:2026fkx}, obtained from
\eqref{eq:bw} with $y = u$ and $f = 4Q$, and \( \theta = \arccos\sqrt{u} \).
The endpoint values \( Q(0) = -\Xib^{2}\ell_2^{2} \) and
\( Q(1) = -\Xia^{2}\ell_1^{2} \) are unchanged. Each rotation plane therefore
still presents a centrifugal barrier at its own axis unless its $\ell_i$
vanishes, the polar motion is still confined to a band between two zeros of
$Q$, and the polar quartic still degenerates to a quadratic when
\( \alpha^{2} = \beta^{2} \). A charged particle on
a charged black hole has the same polar motion as an uncharged one on an
uncharged black hole with the same $\Ecal$, $\Kcal$ and $\ell_i$.

\subsection{The time coordinate and the azimuthal angles}\label{sec:timesol}

With $x(\gamma)$ and $u(\gamma)$ in hand the three cyclic coordinates
follow by quadrature from \eqref{eq:killingblock}. In the rescaled
variables they read
\begin{equation} \label{eq:quad}
\begin{split}
  \frac{\dd T}{\dd\gamma}
    &= \frac{\mathcal{N}_T(x)}{\bar\Delta(x)}
     + \Xia\Xib\,\Ecal\,\frac{\bar\chi(u)}{\Dth(u)} \,, \\[4pt]
  \frac{\dd\ph_i}{\dd\gamma}
    &= \frac{\mathcal{N}_i(x)}{\bar\Delta(x)}
     + \frac{\Xii \ell_i}{\mu_i^{2}}
     + \Lambda\alpha_i\,\Xia\Xib\,\Ecal\,\frac{\bar\chi(u)}{\Dth(u)} \,,
\end{split}
\end{equation}
which is the shape of Eqs.~(57) and (58) of \cite{Sarioglu:2026fkx}, with
\( \bar\chi = \alpha^{2}u + \beta^{2}(1-u) \). The polar parts are those of
\cite{Sarioglu:2026fkx} unchanged. The radial parts are built from the two
quadratics
\begin{equation} \label{eq:NM}
\begin{split}
  N(x) &:= \Xir \bar R_1 \bar R_2\,\Psi
        = \Ecal\,\bar R_1 \bar R_2
          - \Xir \bigl( \alpha\ell_1 \bar R_2 + \beta\ell_2 \bar R_1 \bigr) , \\[2pt]
  N_q(x) &:= x\,\bar\Psi_q
        = N(x) - \Qcal\,\bar\Ncal + \sqrt{3}\,e\,\Qcal\,x \,,
\end{split}
\end{equation}
which coincide at \( \Qcal = 0 \). In terms of them, the numerators of the
radial parts of \eqref{eq:quad} are
\begin{align}
  \mathcal{N}_T &:= \frac{1}{x\,\Xir}
     \Bigl[\, \bigl( \Xia\Xib\,\Ecal\,x^{2} - N \bigr)\,\bar\Delta
            + \bigl( \bar R_1 \bar R_2 + \alpha\beta\Qcal \bigr)\,\Xir\,N_q
     \,\Bigr] , \label{eq:NTNi}\\[4pt]
  \mathcal{N}_i &:= \frac{1}{x\,\Xir \bar R_i}
     \Bigl[\, \bigl( \Lambda\alpha_i \Xia\Xib\,\Ecal\,x^{2} \bar R_i
                   + \Xii(\alpha_j^{2}-\alpha_i^{2})\,\ell_i\,x\,\Xir
                   - \alpha_i \Xii\,N \bigr)\,\bar\Delta
            + \Xii \bigl( \alpha_i \bar R_j + \alpha_j \Qcal \bigr)
              \Xir \bar R_i\,N_q \,\Bigr] , \notag
\end{align}
with \( j \neq i \) throughout.

All three divisions are exact. The division by $\Xir$ is removed by
Eq.~(94) of \cite{Sarioglu:2026fkx}. The division by $\bar R_i$ is removed
by evaluating at \( x = -\alpha_i^{2} \), as is done below its Eq.~(111).
The division by $x$ is removed by
\begin{equation} \label{eq:atzero}
  N(0) = -\,\alpha\beta\,\bar\Ncal \,, \qquad
  N_q(0) = -\,(\alpha\beta+\Qcal)\,\bar\Ncal \,, \qquad
  \bar\Delta(0) = (\alpha\beta+\Qcal)^{2} \,.
\end{equation}
The last of these three relations says that the constant added to
$\bar\Delta$ in \eqref{eq:Dbar} completes a square. Both quotients are cubics, with leading
coefficients \( \Xia\Xib\Ecal \) and \( \Lambda\alpha_i\Xia\Xib\Ecal \),
i.e. exactly those of \cite{Sarioglu:2026fkx}, and at \( \Qcal = 0 \) they
reduce to its Eqs.~(95) and (112). The only poles of the radial parts of
\eqref{eq:quad} are therefore the zeros of $\bar\Delta$, the positive ones
among which locate the horizons. The apparent singularities at
\( \Xir = 0 \) and \( \bar R_i = 0 \), present term by term, are absent from
the sum.

Because the leading coefficients are unchanged, so is the partial fraction.
Write $x_1$, $x_2$, $x_3$ for the zeros of $\bar\Delta$, so that
\( \bar\Delta(x) = -\Lambda\,(x-x_1)(x-x_2)(x-x_3) \), and take them simple,
which they are for generic values of \eqref{eq:params}. Then
\begin{equation} \label{eq:pf}
  \frac{\mathcal{N}_T(x)}{\bar\Delta(x)}
    = -\,\frac{\Xia\Xib\,\Ecal}{\Lambda}
      + \sum_{h=1}^{3} \frac{\mathcal{C}_h}{x - x_h} \,,
  \qquad
  \mathcal{C}_h := \frac{\mathcal{N}_T(x_h)}{\bar\Delta'(x_h)} \,,
\end{equation}
and the constant is again cancelled by the one that
\( \bar\chi/\Dth = (1 - 1/\Dth)/\Lambda \) delivers from the polar part.
Only simple poles survive, so the quadratures are elliptic integrals of the
third kind alone whenever \( \Lambda \neq 0 \). With simple poles only, the
second kind would need the quadrature of $x$ or of $u$ itself, and the
argument of Sec.~V\,D of \cite{Sarioglu:2026fkx}, through its Eq.~(99), shows
that for a nondegenerate lattice \( \int x\,\dd\gamma \) is of the second
kind exactly when \( p_4 = 0 \). Since \( p_4 = -\Lambda\eps \) by \eqref{eq:p43}, neither
charge can change that. In $T$ these quadratures appear only in the flat
limit of Sec.~\ref{sec:flat}, where $\bar\Delta$ drops to a quadratic and the
time equation acquires a polynomial part. The affine parameter of
Sec.~\ref{sec:affine} is built from them, and there the second kind arises
for null orbits as well. Both \eqref{eq:pf} and the residues that follow from it are
written for simple zeros. Two of the $x_h$ coincide whenever the horizon is
degenerate, and the supersymmetric member of that family is taken up in
Sec.~\ref{sec:bps}.

The residues are where the charges show. At a zero of $\bar\Delta$ the
first bracket of each line of \eqref{eq:NTNi} drops out, leaving
\begin{equation} \label{eq:resid}
  \mathcal{N}_T(x_h)
    = \Bigl[\, \bigl( \bar R_1 \bar R_2 + \alpha\beta\Qcal \bigr)
               \bar\Psi_q \,\Bigr]_{x_h} ,
  \qquad
  \mathcal{N}_i(x_h)
    = \Bigl[\, \Xii \bigl( \alpha_i \bar R_j + \alpha_j \Qcal \bigr)
               \bar\Psi_q \,\Bigr]_{x_h} .
\end{equation}
The two prefactors are \( x\,\lch^{\tau} \) and \( x\,\lch^{\ph_i} \), i.e.
the components of \eqref{eq:lhatI} rescaled. Introducing the angular
velocities of $\lch$ in the frame of \eqref{eq:ds2I},
\begin{equation} \label{eq:Omdef}
  \Omega_i(x) := \frac{\lch^{\ph_i}}{\lch^{\tau}}
     = \frac{\Xii \bigl( \alpha_i \bar R_j + \alpha_j \Qcal \bigr)}
            {\bar R_1 \bar R_2 + \alpha\beta\Qcal} \,,
\end{equation}
which are those of \eqref{eq:horizon} in units of $1/r_0$, shifted by
$\Lambda\alpha_i$, and reduce to
\( \alpha_i\Xii/\bar R_i \) at \( \Qcal = 0 \), the second of
\eqref{eq:resid} becomes \( \Omega_i(x_h)\,\mathcal{N}_T(x_h) \). The
azimuthal residue
\( \mathcal{C}_{i,h} := \mathcal{N}_i(x_h)/\bar\Delta'(x_h) \) is therefore
\( \Omega_i(x_h)\,\mathcal{C}_h \), exactly as in Eq.~(113) of
\cite{Sarioglu:2026fkx}.

What $\bar\Psi_q$ carries is read off from \eqref{eq:Psq}. Since
\( \lch^{\mu}\kf_{\mu} = \rhs \) and \( A = \sqrt{3}\,q\,\kf/\rhs \) by
\eqref{eq:gaugek}, the contraction \( \lch^{\mu}A_{\mu} = \sqrt{3}\,q \) is
independent of $r$, so that \( \Psq = -\lch^{\mu}(p_{\mu} - eA_{\mu}) \)
exactly. In the rescaled variables this reads
\begin{equation} \label{eq:super}
  \bar\Psi_q(x) = \lch^{\tau}(x)
    \left[\, E - \sum_{i=1}^{2}\Omega_i(x)\,\ell_i + e\,\Phi(x) \,\right] ,
  \qquad
  \Phi(x) := \frac{\sqrt{3}\,\Qcal\,x}
                  {\bar R_1 \bar R_2 + \alpha\beta\Qcal} \,,
\end{equation}
identically in $x$ (recall that \( eq > 0 \) is attractive), whence
\begin{equation} \label{eq:Chres}
  \mathcal{C}_h = \frac{1}{x_h\,\bar\Delta'(x_h)}
     \left\{ \bigl( \bar R_1 \bar R_2 + \alpha\beta\Qcal \bigr)^{2}
       \left[\, E - \sum_{i=1}^{2}\Omega_i\,\ell_i
              + e\,\Phi \,\right] \right\}_{x_h} .
\end{equation}
At the event horizon $\Phi$ is the electrostatic potential of
\cite{Chong:2005hr} and the bracket is the superradiance combination for a
particle of charge-to-mass ratio $e$, in the sign convention fixed below
\eqref{eq:Ham}.

Equation \eqref{eq:Chres} is thus
Eq.~(101) of \cite{Sarioglu:2026fkx} with the charged angular velocities in
place of the uncharged ones and the term $e\Phi$ added. A particle sitting
at the charged superradiant threshold of a given horizon receives no
contribution at all from that zero, in $T$ and in both angles at once.

Equations \eqref{eq:resid}--\eqref{eq:Chres} take \( x_h \neq 0 \) and
\( \bar R_1 \bar R_2 + \alpha\beta\Qcal \neq 0 \) at $x_h$. By
\eqref{eq:atzero}, \( x = 0 \) is a zero of $\bar\Delta$ only when
\( \Qcal = -\alpha\beta \). Its residues are then
\( \mathcal{N}_T(0)/\bar\Delta'(0) \) and \( \mathcal{N}_i(0)/\bar\Delta'(0) \),
with the division by $x$ in \eqref{eq:NTNi} carried out first, i.e.
\( \mathcal{C}_0 = \alpha\beta\,\bar\Ncal \) in $T$ and
\( \mathcal{C}_{i,0} = \Xii\,\alpha_j\,\bar\Ncal \) in $\ph_i$.

The polar parts of \eqref{eq:quad} carry no charge, so their collection into
simple poles proceeds word for word as in Secs.~V\,D and V\,E of
\cite{Sarioglu:2026fkx}.
With \( \mu_1^{2} = 1-u \), \( \mu_2^{2} = u \),
\( \Dth = \Lambda\delta\,(u - u_\Lambda) \),
\( u_\Lambda := -\Xib/(\Lambda\delta) \) and
\( c_\theta := \Xia\Xib\Ecal/(\Lambda\delta) \),
\begin{equation} \label{eq:final}
\begin{split}
  \frac{\dd T}{\dd\gamma}
    &= \sum_{h=1}^{3} \frac{\mathcal{C}_h}{x - x_h}
       - \frac{c_\theta}{\Lambda}\,\frac{1}{u - u_\Lambda} \,, \\[4pt]
  \frac{\dd\ph_1}{\dd\gamma}
    &= \sum_{h=1}^{3} \frac{\mathcal{C}_{1,h}}{x - x_h}
       - \frac{\Xia \ell_1}{u-1} - \frac{\alpha\,c_\theta}{u - u_\Lambda} \,,
       \\[4pt]
  \frac{\dd\ph_2}{\dd\gamma}
    &= \sum_{h=1}^{3} \frac{\mathcal{C}_{2,h}}{x - x_h}
       + \frac{\Xib \ell_2}{u} - \frac{\beta\,c_\theta}{u - u_\Lambda} \,,
\end{split}
\end{equation}
which are Eqs.~(98) and (114)--(115) of \cite{Sarioglu:2026fkx} with the
$\mathcal{C}_h$ of \eqref{eq:Chres} and with
\( \mathcal{C}_{i,h} = \Omega_i(x_h)\,\mathcal{C}_h \), the $\Omega_i$ being
those of \eqref{eq:Omdef}, wherever these are defined.

Integrating a simple pole along the orbit is done once and for all in
Sec.~V\,D of \cite{Sarioglu:2026fkx}. Let $\zeta$ and $\sigma$ be the
Weierstrass functions of the lattice at hand, normalized by
\( \zeta' = -\wp \) and \( \sigma'/\sigma = \zeta \), not to be confused
with the Mino parameter of \eqref{eq:mino}, and let
\begin{equation} \label{eq:third}
  \Pi(z;v) := \frac{1}{\wp'(v)}
    \left[\; 2z\,\zeta(v) + \ln\frac{\sigma(v-z)}{\sigma(v+z)} \;\right] ,
  \qquad\mbox{so that}\qquad
  \frac{\partial \Pi}{\partial z}(z;v) = \frac{1}{\wp(z) - \wp(v)} \,,
\end{equation}
be the elliptic integral of the third kind in Weierstrass form. With $x_R$
a zero of $P$ and $u_R$ one of $Q$, the two primitives
\begin{equation} \label{eq:AA}
\begin{split}
  \mathcal{A}_r(x_*;z) &:= \frac{z}{x_R - x_*}
      - \frac{P'(x_R)}{(x_R-x_*)^{2}}\;\Pi^{(r)}(z;v_*) \,,
  \qquad
  \wp^{(r)}(v_*) = \frac{P''(x_R)}{6} - \frac{P'(x_R)}{x_R-x_*} \,,
  \\[4pt]
  \mathcal{A}_\theta(u_*;z) &:= \frac{z}{u_R - u_*}
      - \frac{Q'(u_R)}{(u_R-u_*)^{2}}\;\Pi^{(\theta)}(z;w_*) \,,
  \qquad
  \wp^{(\theta)}(w_*) = \frac{Q''(u_R)}{6} - \frac{Q'(u_R)}{u_R-u_*} \,,
\end{split}
\end{equation}
built from the invariants \eqref{eq:ginv} of the respective sectors,
satisfy \( \dd\mathcal{A}_r/\dd\gamma = 1/(x-x_*) \) and
\( \dd\mathcal{A}_\theta/\dd\gamma = 1/(u-u_*) \). Writing
\( [\, g \,]_{\gamma_0}^{\gamma} := g(\gamma) - g(\gamma_0) \), letting
$z_r$ and $z_\theta$ be measured from the Mino times at which $x_R$ and
$u_R$ are attained, and continuing the logarithm of \eqref{eq:third} along
the orbit as in Sec.~V\,D of \cite{Sarioglu:2026fkx}, \eqref{eq:final}
integrates to
\begin{equation} \label{eq:solution}
\begin{split}
  T(\gamma) &= T(\gamma_0)
    + \sum_{h=1}^{3} \mathcal{C}_h
      \Bigl[\, \mathcal{A}_r(x_h;z_r) \,\Bigr]_{\gamma_0}^{\gamma}
    - \frac{c_\theta}{\Lambda}
      \Bigl[\, \mathcal{A}_\theta(u_\Lambda;z_\theta)
      \,\Bigr]_{\gamma_0}^{\gamma} \,, \\[4pt]
  \ph_1(\gamma) &= \ph_1(\gamma_0)
    + \sum_{h=1}^{3} \mathcal{C}_{1,h}
      \Bigl[\, \mathcal{A}_r(x_h;z_r) \,\Bigr]_{\gamma_0}^{\gamma}
    - \Xia \ell_1
      \Bigl[\, \mathcal{A}_\theta(1;z_\theta) \,\Bigr]_{\gamma_0}^{\gamma}
    - \alpha\,c_\theta
      \Bigl[\, \mathcal{A}_\theta(u_\Lambda;z_\theta)
      \,\Bigr]_{\gamma_0}^{\gamma} \,, \\[4pt]
  \ph_2(\gamma) &= \ph_2(\gamma_0)
    + \sum_{h=1}^{3} \mathcal{C}_{2,h}
      \Bigl[\, \mathcal{A}_r(x_h;z_r) \,\Bigr]_{\gamma_0}^{\gamma}
    + \Xib \ell_2
      \Bigl[\, \mathcal{A}_\theta(0;z_\theta) \,\Bigr]_{\gamma_0}^{\gamma}
    - \beta\,c_\theta
      \Bigl[\, \mathcal{A}_\theta(u_\Lambda;z_\theta)
      \,\Bigr]_{\gamma_0}^{\gamma} \,,
\end{split}
\end{equation}
which with \eqref{eq:xsol} and the polar solution of
Sec.~\ref{sec:polarsol} completes the integration.

Three cases need a word. The first concerns $x_R$. Equations
\eqref{eq:AA} and \eqref{eq:solution} use a simple reference zero on the
chosen branch, i.e. a simple zero of $P$ at an end of the interval on which
$x(\gamma)$ moves, which $x(\gamma)$ then reaches at a real Mino time. That
zero need not lie on the stretch of the orbit one follows. It may lie inside
a horizon, or at negative $x$, and only the Mino time at which the continued
solution reaches it enters \eqref{eq:solution}. Such a zero is missing in
two situations only. In one, \( P > 0 \) for every real $x$, which with
\( p_4 = -\Lambda\eps \) requires \( \Lambda > 0 \) and \( \eps = -1 \) and
so does not occur on the AdS black hole. In the other, no simple zero is
accessible because $P$ has a multiple root at the end of the interval, as
for a null orbit that tends to a spherical one, which it approaches only as
\( \gamma \to \pm\infty \). The Weierstrass lattice is then degenerate, and
the corresponding motion and quadratures are evaluated in the elementary
limit. A constant $x$, at a multiple root, simply makes the radial parts of
\eqref{eq:final} constant. All of this applies to $u_R$ and the polar motion
as well. The second case is a pole at a zero of
$P$ or $Q$, where \eqref{eq:third} and \eqref{eq:AA} are not defined. Its
coefficient vanishes there, so the term is simply absent from
\eqref{eq:solution}. Indeed, at a zero \( x_h \neq 0 \),
\( P(x_h) = x_h\,\bar\Psi_q(x_h)^{2} \) by \eqref{eq:Pdef}, which vanishes
only with the bracket of \eqref{eq:Chres}. At \( x_h = 0 \) one finds
\( P(0) = -\bar\Delta'(0)\,\bar\Ncal^{2} \), and all three residues there
are proportional to $\bar\Ncal$. Finally \( Q(1) = -\Xia^{2}\ell_1^{2} \),
\( Q(0) = -\Xib^{2}\ell_2^{2} \) and
\( Q(u_\Lambda) = -\Xia\Xib\,\Ecal^{2}u_\Lambda(1-u_\Lambda)/\Lambda \),
each of which vanishes only with the coefficient of its pole in
\eqref{eq:final}. The third case is a zero of $\bar\Delta$ that is not real. It needs nothing
new. Such zeros occur in conjugate pairs, and so do their $\mathcal{C}_h$
and $\mathcal{C}_{i,h}$ and the corresponding $v_*$ of \eqref{eq:AA}, so the
two contributions of a pair to \eqref{eq:solution} add to twice a real part.

The two structural
remarks of \cite{Sarioglu:2026fkx} survive with their new ingredients. At
every zero $x_h$ at which \eqref{eq:Omdef} is defined,
\( \mathcal{C}_{i,h} = \Omega_i(x_h)\,\mathcal{C}_h \), so that the whole
contribution of that zero cancels from \( \ph_i - \Omega_i(x_h)T \). The pole
at $u_\Lambda$ enters $\ph_i$ with $\Lambda\alpha_i$ times its coefficient in
$T$, so that it cancels from \( \ph_i - \Lambda\alpha_i T \).

\subsection{The affine parameter}\label{sec:affine}

Undoing \eqref{eq:mino} in the rescaled variables gives
\begin{equation} \label{eq:affine}
  \frac{\dd\eta}{\dd\gamma} = \bar\rho^{2} = x + \bar\chi
    = x + \beta^{2} + \delta\,u \,,
\end{equation}
with $\eta$ proper time for \( \eps = -1 \) and an affine parameter along
the ray for \( \eps = 0 \). What this asks for are the quadratures of $x$
and of $u$ themselves. The angles $\ph_i$ never need them, and $T$ needs them
only in the flat limit. They are carried out in Sec.~V\,F
of \cite{Sarioglu:2026fkx}, and the
coefficients that appear there, its Eq.~(121), involve nothing but $p_4$ and
\( q_4 = \delta^{2}p_4 \). By \eqref{eq:p43} neither charge touches either.
Section V\,F of \cite{Sarioglu:2026fkx} therefore applies word for word. For
a nondegenerate lattice $\eta$ is of the third kind like $T$, and it drops to
the second kind exactly when \( p_4 = -\Lambda\eps \) vanishes, i.e. for null
orbits and in the flat limit. On a bound orbit it advances secularly while
$x$ and $u$ oscillate. The charges enter the affine parameter only through $x(\gamma)$, and
there only through the $p_k$.

\section{Limits and degenerate cases}\label{sec:limits}

Several special cases of the ten parameters \eqref{eq:params} return
problems that are already known, and taking them is the natural check on
Secs.~\ref{sec:hj}--\ref{sec:bw}. Three are limits in which a parameter is
switched off. Setting \( \Qcal = 0 \) must give \cite{Sarioglu:2026fkx},
setting \( \Lambda = 0 \) must give the asymptotically flat member of the
family, and setting both must give the five-dimensional Myers--Perry black
hole. The other two are degenerations at fixed parameter count, i.e. equal
rotations, where the polar sector turns elementary, and the supersymmetric
black hole, where $\bar\Delta$ acquires a double zero and the partial
fraction of Sec.~\ref{sec:timesol} has to be redone. We take the five in
turn.

\subsection{The uncharged limit}\label{sec:uncharged}

Nothing in Secs.~\ref{sec:metric}--\ref{sec:bw} carries an inverse power of
$\Qcal$, so this limit is immediate. The cubic \eqref{eq:Dbar} loses its
constant and becomes Eq.~(60) of \cite{Sarioglu:2026fkx}, the coefficients
\eqref{eq:pcorr} become its Eqs.~(66a)--(66e), and \eqref{eq:NM} leaves
\( N_q = N \). In the quadratures, \( \bar\Psi_q \to \bar V \Psi \) and
\( \Phi \to 0 \), so that \eqref{eq:super} collapses to
\( \Xir \Psi = E - \sum_i \Omega_i \ell_i \), the angular velocities
\eqref{eq:Omdef} become \( \alpha_i \Xii/\bar R_i \), which is Eq.~(100) of
\cite{Sarioglu:2026fkx}, and the two cubics \eqref{eq:NTNi} become its
Eqs.~(95) and (112). The residues \eqref{eq:Chres} are then its Eq.~(101)
and the solution \eqref{eq:solution} is its Eqs.~(107) and (116)--(117).

One point is worth making separately. The particle's charge does not have to
be switched off with the black hole's. Every place at which $e$ enters,
i.e. \eqref{eq:Psq}, \eqref{eq:p2c}--\eqref{eq:p0c} and \eqref{eq:NM},
carries an explicit factor of $\Qcal$, so $e$ disappears from the problem
the moment the black hole is uncharged. This is as it must be. At $q=0$ the
potential \eqref{eq:gaugek} vanishes identically, so there is no field for
the particle to respond to and a charged particle on an uncharged
Kerr--(A)dS black hole follows a geodesic.

\subsection{The flat limit}\label{sec:flat}

At \( \Lambda = 0 \) one has \( \Xia = \Xib = \Xir = \Dth = 1 \) and
\( \Ecal = E \), and \eqref{eq:cclp} becomes the asymptotically flat charged
rotating black hole of five-dimensional minimal supergravity. No
five-dimensional Kerr--Newman solution of the Einstein--Maxwell equations is
known in closed form, so this solution of the Einstein--Maxwell--Chern--Simons
equations, and not a higher-dimensional Kerr--Newman metric, is the charged
rotating black hole that the flat limit produces \cite{Paranjape:2016oly}.

Four things change. First, \( p_4 = -\Lambda\eps \) and
\( q_4 = -\Lambda\delta^{2}\eps \) both vanish, so the two polynomials drop
to cubics, with
\begin{equation} \label{eq:flatlead}
  p_3 = E^{2} + \eps \,, \qquad q_3 = -\,\delta\,\bigl( E^{2} + \eps \bigr) .
\end{equation}
Neither charge appears, so the drop is the one already recorded in
Sec.~V\,G of \cite{Sarioglu:2026fkx}, including the further drop to
quadratics when \( E^{2} + \eps = 0 \). Second, the bracket multiplying $c$
in \eqref{eq:p0c} loses its last term, and with $\Ecal$ written as $E$ it
becomes
\begin{equation} \label{eq:flatp0}
  -\Kcal - E\bigl[\, (\alpha^{2}+\beta^{2})E
                   - 2(\alpha\ell_1 + \beta\ell_2) \,\bigr] .
\end{equation}
Third, \eqref{eq:Dbar} drops from a cubic to the quadratic
\( \bar\Delta = \bar R_1 \bar R_2 - x + (\alpha\beta+\Qcal)^{2}
   - \alpha^{2}\beta^{2} \),
whose two zeros are the horizons of the flat solution. Its third zero has
escaped to infinity, and the polar pole at $u_\Lambda$ has escaped with it,
so the limit is to be taken on \eqref{eq:quad} rather than on
\eqref{eq:final}. Fourth, $\mathcal{N}_T$ remains a cubic while
$\mathcal{N}_i$ drops to degree one, so that the time equation acquires a
polynomial part and the azimuthal equations do not,
\begin{equation} \label{eq:flatquad}
\begin{split}
  \frac{\dd T}{\dd\gamma}
    &= E\,\bigl( \bar\rho^{2} + 1 \bigr) + \sqrt{3}\,e\,\Qcal
     + \sum_{h=1}^{2} \frac{\mathcal{C}_h}{x - x_h} \,, \\[4pt]
  \frac{\dd\ph_i}{\dd\gamma}
    &= \frac{\ell_i}{\mu_i^{2}}
     + \sum_{h=1}^{2} \frac{\mathcal{C}_{i,h}}{x - x_h} \,,
  \qquad
  \Omega_i(x) = \frac{\alpha_i \bar R_j + \alpha_j \Qcal}
                     {\bar R_1 \bar R_2 + \alpha\beta\Qcal} \,,
\end{split}
\end{equation}
the last being the angular velocities of Eq.~(7) of \cite{Chong:2005hr} at
$g=0$. The residues follow from the polynomial definitions in
Sec.~\ref{sec:timesol}, using the quadratic $\bar\Delta$, and
\( \mathcal{C}_{i,h} = \Omega_i(x_h)\,\mathcal{C}_h \) with the $\Omega_i$ of
\eqref{eq:flatquad} wherever these are defined.

The constant \( \sqrt{3}\,e\,\Qcal \) in \eqref{eq:flatquad} is the only
trace the two charges leave on the shape of the quadratures. The particle's
charge adds a term linear in the Mino parameter to the coordinate time and
no such term to the two angles, which it reaches only through $x(\gamma)$
and the residues. Since \( p_4 = 0 \) here, the integrals
\( \int x\,\dd\gamma \) and \( \int u\,\dd\gamma \) are of the second kind,
by the argument below \eqref{eq:pf}, and they are supplied by the two
functions $\mathcal{Z}_r$ and $\mathcal{Z}_\theta$ of Eq.~(127) of
\cite{Sarioglu:2026fkx}. With \( \bar\rho^{2} = x + \beta^{2} + \delta u \),
\begin{equation} \label{eq:flatT}
  T(\gamma) = T(\gamma_0)
    + \Bigl[ E\bigl(1+\beta^{2}\bigr) + \sqrt{3}\,e\,\Qcal \Bigr]
      (\gamma-\gamma_0)
    + E \Bigl\{ \bigl[\, \mathcal{Z}_r \,\bigr]_{\gamma_0}^{\gamma}
      + \delta \bigl[\, \mathcal{Z}_\theta \,\bigr]_{\gamma_0}^{\gamma}
      \Bigr\}
    + \sum_{h=1}^{2} \mathcal{C}_h
      \bigl[\, \mathcal{A}_r(x_h;z_r) \,\bigr]_{\gamma_0}^{\gamma} \,,
\end{equation}
in the notation of Eq.~(128) of \cite{Sarioglu:2026fkx}, while the two angles
are its Eqs.~(116)--(117) with \( \Xia = \Xib = 1 \), with the sums
truncated to $h = 1,2$ and with the $u_\Lambda$ terms deleted. The affine
parameter is its Eq.~(123) with the cubics of this limit. As in
Sec.~\ref{sec:affine}, the charges reach it only through $x(\gamma)$, i.e.
through \( p_2 \), \( p_1 \) and \( p_0 \).

It remains to set this against the literature, since the flat limit at
\( e = 0 \) is precisely the problem solved in \cite{Paranjape:2016oly}. Their
radial function, their Eq.~(4), is our \( x\Dr \) at \( \lambda = 0 \), and
they already use \( x = r^{2} \). Writing $\Phi$ and $\Psi$ for their two
angular momenta, the dictionary is
\begin{equation} \label{eq:PRdict}
  \Phi = -\,L_1 \,, \qquad \Psi = -\,L_2 \,, \qquad \delta_{\rm PR} = -\eps \,,
\end{equation}
i.e. their angles run the other way, exactly as those of
\cite{Frolov:2003en} do in the comparison made in Sec.~IV\,B of
\cite{Sarioglu:2026fkx}. With \eqref{eq:PRdict} their radial polynomial $X$ and
their polar polynomial $\Xi$, their Eqs.~(25) and (29), are identically
$4P$ and $4Q$ of \eqref{eq:PQode} at \( \lambda = 0 \) and \( e = 0 \), in
units with \( r_0 = 1 \).
Their treatment and ours therefore agree term by term, and differ only in
route. Both polynomials being cubics here, they reduce them by the
classical affine substitution, their Eq.~(45), which is Eq.~(126) of
\cite{Sarioglu:2026fkx}, whereas \eqref{eq:xsol} covers the cubic without
modification and admits an arbitrary starting point.

At \( e \neq 0 \) the flat limit is the charged particle on that black hole,
for which \cite{Igata:2010ny} established the constants of motion. Its
quadratic one, Eq.~(70) there, is the $K$ of \eqref{eq:theta-eq} itself,
once the product of their charge and their gauge potential is read as our
$eA$. The
two look different, because that one is written in the canonical momenta and
carries terms linear and quadratic in the gauge potential, where $K$ carries
none. The Killing tensor used there contains a term \( -\chit\,g^{\mu\nu} \),
so its contraction with $p_\mu p_\nu$ contains
\( -\chit\,g^{\mu\nu}p_\mu p_\nu \), and the potential terms are precisely
the ones that complete that into
\( -\chit\,g^{\mu\nu}(p-eA)_\mu(p-eA)_\nu = -\chit\,\eps \) by
\eqref{eq:Ham}. The potential cancels out of the constant, and what is left
is \eqref{eq:theta-eq} at \( \lambda = 0 \). We have not found the orbits
themselves integrated in closed form in \cite{Igata:2010ny}.

\subsection{The Myers--Perry limit}\label{sec:mp}

The two sets of changes superpose. With \( \Qcal = 0 \) and
\( \Lambda = 0 \) one has \( \bar\Delta = \bar R_1 \bar R_2 - x \),
\( \Omega_i = \alpha_i/\bar R_i \), \( \Phi = 0 \), and the constant
\( \sqrt{3}\,e\,\Qcal \) of \eqref{eq:flatquad} is gone with the rest of the
charge dependence, so that
\begin{equation} \label{eq:mpquad}
  \frac{\dd T}{\dd\gamma} = E\,\bigl( \bar\rho^{2} + 1 \bigr)
     + \sum_{h=1}^{2} \frac{\mathcal{C}_h}{x - x_h} \,,
  \qquad
  \frac{\dd\ph_i}{\dd\gamma} = \frac{\ell_i}{\mu_i^{2}}
     + \sum_{h=1}^{2} \frac{\mathcal{C}_{i,h}}{x - x_h} \,,
\end{equation}
which are Eqs.~(124) and (125) of \cite{Sarioglu:2026fkx}, with
\( \mathcal{C}_{i,h} = \Omega_i(x_h)\,\mathcal{C}_h \) wherever $\Omega_i$ is
defined. Everything else
follows that reference: $T$ is its Eq.~(128), the angles are its
Eqs.~(116)--(117) reduced as above, and the affine parameter is its
Eq.~(123). Written in the variable \( x = r^{2} \), and again with the
orientation of the two rotation planes reversed, this is the system
of \cite{Frolov:2003en}, as recorded in Sec.~IV\,B of
\cite{Sarioglu:2026fkx}.

\subsection{Equal rotations}\label{sec:equal}

At \( \alpha = \beta \) one has \( \delta = 0 \), so that
\( \bar\chi = \alpha^{2} \) and \( \Dth = \Xi \) become constants, where
\( \Xi := \Xia = \Xib \). The radial sector keeps its form. The charges
enter it through \eqref{eq:Dbar} and through the corrections to the
\( p_k^{\,0} \) in \eqref{eq:pcorr}, none of which involves $\delta$.
Setting \( \delta = 0 \) therefore changes only the \( p_k^{\,0} \), as
in \cite{Sarioglu:2026fkx}, and leaves \( p_4 = -\Lambda\eps \), so
$\bar\Delta$ remains a cubic and $P$ a quartic. The polar sector turns
elementary exactly as in \cite{Sarioglu:2026fkx}, since \( q_4 = q_3 = 0 \)
leaves $Q$ a quadratic and $Q$ carries no charge at all. Its solution is the
sinusoid of Eq.~(131) there, and $\mathcal{A}_\theta$ is replaced by the
elementary expression of its Eq.~(132).

In \eqref{eq:final} the constants $c_\theta$ and $u_\Lambda$ diverge
together while their ratio stays finite, at
\( c_\theta/u_\Lambda = -\Xia\Ecal \), so the limit is again taken on
\eqref{eq:quad}. The two polar terms collapse to constants, and with
\( \bar R := x + \alpha^{2} \),
\begin{equation} \label{eq:eqrot}
\begin{split}
  \frac{\dd T}{\dd\gamma} &= -\,\frac{\Xi\,\Ecal}{\Lambda}
     + \sum_{h=1}^{3} \frac{\mathcal{C}_h}{x - x_h} \,, \\[4pt]
  \frac{\dd\ph_i}{\dd\gamma} &= -\,\alpha\,\Xi\,\Ecal
     + \sum_{h=1}^{3} \frac{\mathcal{C}_{i,h}}{x - x_h}
     + \frac{\Xi\,\ell_i}{\mu_i^{2}} \,,
  \qquad
  \Omega(x) := \frac{\alpha\,\Xi\,\bigl( \bar R + \Qcal \bigr)}
                    {\bar R^{2} + \alpha^{2}\Qcal} \,,
\end{split}
\end{equation}
which are Eqs.~(129) and (130) of \cite{Sarioglu:2026fkx} with the charged
$\bar\Delta$, $\Omega$ and $\mathcal{C}_h$ in place of the uncharged ones,
and with \( \mathcal{C}_{1,h} = \mathcal{C}_{2,h} = \Omega(x_h)\,\mathcal{C}_h \)
wherever $\Omega$ is defined.
The angular velocity is now common to the two rotation planes, and reduces
to \( \alpha\Xi/\bar R \) at \( \Qcal = 0 \). Both $T$ and the two angles
acquire a term linear in the Mino parameter, the radial contributions to
$\ph_1$ and $\ph_2$ have become identical, so that the two angles differ
only through their centrifugal terms, and the affine parameter loses its
polar part because \( \bar\rho^{2} = x + \alpha^{2} \). The charges touch
none of this. They enter \eqref{eq:eqrot} only through $\Omega$ and through
the residues.

\subsection{The BPS limit}\label{sec:bps}

A BPS black hole is one that saturates the bound that supersymmetry places
between its mass and its charges.\footnote{BPS abbreviates
Bogomol'nyi--Prasad--Sommerfield.} Supersymmetry requires
\( \Lambda < 0 \), so write
\( \bar g := \sqrt{-\Lambda} = r_0\,g \) for the rescaled gauge coupling.
The supersymmetry condition of \cite{Chong:2005hr}, its Eq.~(14), is
\( q = m/[1+(a+b)g] \), which in the variables \eqref{eq:params} reads
\begin{equation} \label{eq:bpsQ}
  \Qcal = \frac{1}{2\bigl[\, 1 + (\alpha+\beta)\,\bar g \,\bigr]} \,.
\end{equation}
This alone leaves a supersymmetric solution that is in general not a black
hole. A regular horizon needs the further condition of \cite{Chong:2005hr},
its Eq.~(20), which with \eqref{eq:bpsQ} becomes
\begin{equation} \label{eq:bpshor}
  \Qcal\,\bar g = (\alpha+\beta)\,
     \bigl( 1 + \alpha\bar g \bigr)\bigl( 1 + \beta\bar g \bigr) .
\end{equation}
Under \eqref{eq:bpsQ} and \eqref{eq:bpshor} together the cubic
\eqref{eq:Dbar} factorizes,
\begin{equation} \label{eq:bpsDbar}
  \bar\Delta(x) = \bigl( x - x_s \bigr)^{2}
     \Bigl[\, \bar g^{2} x
            + \bigl( 1 + (\alpha+\beta)\bar g \bigr)^{2} \,\Bigr] ,
  \qquad
  x_s := \frac{\alpha + \beta + \alpha\beta\,\bar g}{\bar g} \,,
\end{equation}
which is Eq.~(21) of \cite{Chong:2005hr}. Its third zero,
\( -\bigl(1+(\alpha+\beta)\bar g\bigr)^{2}/\bar g^{2} \), is negative and is
therefore not a horizon, while $x_s$ is positive precisely when the no-CTC
condition of \cite{Chong:2005hr}, its Eq.~(23), holds.\footnote{CTC
abbreviates closed timelike curve, and the condition in question is the one
that excludes such curves.} The double zero is
the degenerate horizon, and the surface gravity vanishes with
\( \bar\Delta'(x_s) \), where the prime indicates differentiation with
respect to the argument, here $x$.

A double zero is the one case the partial fraction \eqref{eq:pf} and the
residues \eqref{eq:Chres} do not cover, both having been written for simple
zeros. In their place,
\begin{equation} \label{eq:bpspf}
  \frac{\mathcal{N}_T(x)}{\bar\Delta(x)}
    = -\,\frac{\Xia\Xib\,\Ecal}{\Lambda}
      + \frac{\mathcal{D}_2}{(x-x_s)^{2}}
      + \frac{\mathcal{D}_1}{x-x_s}
      + \frac{\mathcal{C}_3}{x-x_3} \,,
\end{equation}
with \( \mathcal{D}_2 = \mathcal{N}_T(x_s)/[\bar g^{2}(x_s-x_3)] \) and
$\mathcal{D}_1$ the derivative of \( \mathcal{N}_T(x)/[\bar g^{2}(x-x_3)] \)
at $x_s$. The one
new quadrature this asks for costs nothing. Since
\( \dd\mathcal{A}_r(x_*;z)/\dd\gamma = 1/(x-x_*) \) holds identically in
$x_*$, while $x(\gamma)$ does not depend on $x_*$, differentiation with
respect to $x_*$ gives
\begin{equation} \label{eq:doublepole}
  \frac{\dd}{\dd\gamma}
    \left[ \frac{\partial \mathcal{A}_r}{\partial x_*}(x_*;z) \right]
  = \frac{1}{\bigl( x - x_* \bigr)^{2}} \,,
\end{equation}
so the double pole is integrated by
\( \partial\mathcal{A}_r/\partial x_* \). That derivative is explicit,
because \eqref{eq:AA} is, and it calls for no new transcendent. The three
Weierstrass functions already in use suffice, i.e. the elliptic function
$\wp$ together with the zeta function $\zeta$ and the sigma function
$\sigma$ that enter through $\Pi$ of \eqref{eq:third}. The kind does
change. Differentiating $\Pi$ with respect to its parameter brings in
\( \zeta(z) \) itself, i.e. an integral of the second kind, so the double
pole adds one to $T$ although \( \Lambda \neq 0 \). Nothing in
\eqref{eq:doublepole} is particular to supersymmetry, so the same device
covers any degenerate horizon.

The uncharged problem at equal rotations is already in the literature.
Reference~\cite{Drawer:2020mpw} solves the geodesics of the supersymmetric
black hole of \cite{Gutowski:2004yv}, which is the \( \alpha = \beta \) member of
\eqref{eq:bpsQ} and \eqref{eq:bpshor}, in the same three Weierstrass
functions, and its time quadrature carries the same second-order pole, its
Eqs.~(52) and (53). What \eqref{eq:doublepole} adds is a route to that pole
by differentiation of \eqref{eq:AA} with respect to its parameter. That
route introduces no new transcendent, and it applies unchanged at
\( \alpha \neq \beta \) and \( e \neq 0 \).

What is particular to this limit is what the residues become. Equation \eqref{eq:resid}
used only \( \bar\Delta(x_h) = 0 \), so it survives the degeneration, and
\( \mathcal{N}_T(x_s) \) is still
\( \bigl( \bar R_1 \bar R_2 + \alpha\beta\Qcal \bigr)\bar\Psi_q \) there.
The same holds for \( \mathcal{N}_i(x_s) \), so the two azimuthal quadratures
acquire the same double pole, with coefficients \( \Omega_i(x_s)\mathcal{D}_2 \).
Their simple-pole coefficients, the derivatives of
\( \mathcal{N}_i(x)/[\bar g^{2}(x-x_3)] \) at $x_s$, are in general not
\( \Omega_i(x_s)\mathcal{D}_1 \), so the double pole cancels from
\( \ph_i - \Omega_i(x_s)\,T \), but in general the simple pole does not.
At \( x = x_s \) the angular velocities \eqref{eq:Omdef} and the potential
of \eqref{eq:super} take the values
\begin{equation} \label{eq:bpsOmPhi}
  \Omega_i(x_s) = \bar g + \Lambda\alpha_i \,, \qquad
  \Phi(x_s) = \sqrt{3} \,,
\end{equation}
the $\Lambda\alpha_i$ in the first being the shift \eqref{eq:horizon} back
to the frame of \eqref{eq:cclp}, where both angular velocities are simply
$\bar g$. Their being equal says that $\lch$ is proportional there to the
Killing vector \( \partial_t + g\,\partial_\phi + g\,\partial_\psi \) of
\cite{Chong:2005hr}, its Eq.~(15), the vector that supersymmetry builds as a
bilinear of the Killing spinor. The bracket of \eqref{eq:super} therefore collapses to
\begin{equation} \label{eq:bpsbracket}
  \Ecal - \bar g\,\bigl( \ell_1 + \ell_2 \bigr) + \sqrt{3}\,e \,,
\end{equation}
written in the frame of \eqref{eq:cclp}. This has precisely the same
algebraic form as Eq.~(13) of \cite{Chong:2005hr}, the relation the black
hole itself satisfies, here written in the conserved quantities of the test
particle, with the sign of $e$ the one fixed below
\eqref{eq:Ham}. A particle for which \eqref{eq:bpsbracket} vanishes
therefore has \( \mathcal{N}_T(x_s) = 0 \), hence
\( \mathcal{D}_2 = 0 \) in \eqref{eq:bpspf}. For such an orbit the double
pole drops out, leaving at most a simple one, and \eqref{eq:doublepole} is
not needed. The orbit does not, however, meet the degenerate horizon as it
would an ordinary one. By \eqref{eq:Pdef}, $P$ is $\bar\Delta$ times a
function regular at $x_s$, plus \( x\,\bar\Psi_q^{\,2} \). Both terms now
vanish at least to second order at $x_s$, so $P$ has a zero of order at
least two there, and the orbit reaches the horizon, if at all, only as
\( \gamma \to \pm\infty \).

\section{Discussion and outlook}\label{sec:conclusions}

This paper has carried the construction of \cite{Sarioglu:2026fkx} over to
the general charged rotating AdS black hole of five-dimensional minimal
gauged supergravity \cite{Chong:2005hr}, for a test particle that is itself
charged. The Hamilton--Jacobi equation separates there, by
Sec.~\ref{sec:hj}. The orbit equations reduce in the Mino parameter to
the pair of quartics \eqref{eq:PQode}, by Sec.~\ref{sec:firstorder}. The
radial and polar motions, the time coordinate, the two azimuthal angles and
the affine parameter are then all obtained in closed form in
Sec.~\ref{sec:bw}, in terms of the Weierstrass functions
$\wp$, $\zeta$ and $\sigma$ alone. The same separation governs the charged
scalar field, which is Appendix~\ref{app:kg}.

What makes this possible is a statement about degrees. In five dimensions
the natural radial variable is \( x = r^{2} \), and the two charges reach
$\bar\Delta$ only through the constant added in \eqref{eq:Dbar} and the
coefficients $p_k$ of \eqref{eq:pcorr} below the top two. The quartic
survives, by \eqref{eq:p43}, and the single function $\wp$ with it. This is
not to say that the charges are invisible. They move the branch points of
the quartic, they enter every residue of $T$ and the $\ph_i$ through the
factor $\bar\Psi_q$, and
by \eqref{eq:super} that factor carries the combination
\( E - \sum_i \Omega_i \ell_i + e\Phi \), which Appendix~\ref{app:kg}
returns at a horizon as the charged superradiance factor. What they do not
do is change the class of functions the problem requires.

Section~\ref{sec:limits} is the check on all of it. Switching off the black
hole's charge returns \cite{Sarioglu:2026fkx}, switching off the
cosmological constant returns the asymptotically flat member of the family,
where \eqref{eq:PRdict} identifies our two polynomials, cubics in that
limit, with the radial and polar polynomials of \cite{Paranjape:2016oly},
and switching off both returns
Myers--Perry. Equal rotations make the polar sector elementary. The
supersymmetric case is the one degeneration that changes the method and not
only the answer. There $\bar\Delta$ acquires a double zero,
\eqref{eq:bpsDbar}, the partial fraction of Sec.~\ref{sec:timesol} has to be
redone, and the residue bracket \eqref{eq:bpsbracket} takes the form of the
BPS relation of \cite{Chong:2005hr}, read for the test particle.

\subsection{Comparison with four-dimensional
            Kerr--Newman--(A)dS}\label{sec:d4}

Section~IV\,E of \cite{Sarioglu:2026fkx} sets the five-dimensional degrees
against the uncharged four-dimensional ones, in its Table~II, and isolates a
single entry of degree six, the timelike Kerr--(A)dS case, which is what
forces the Kleinian $\sigma$ functions there. Switching on the two charges
raises a question that table does not answer. By \eqref{eq:p43} neither charge
changes the degree in five dimensions. What follows records that neither
changes it in four either, and draws the consequence for the four-dimensional
literature.

Throughout, $r$ is the Boyer--Lindquist radial coordinate of
Kerr--Newman--(A)dS, $\Lambda_4$ the four-dimensional cosmological constant
and \( \lambda_4 := \Lambda_4/3 \). For a particle of charge-to-mass ratio
$e$ the
Hamilton--Jacobi equation separates here as it does for a neutral one. Carrying the separation through and reading off the degree
of the radial polynomial gives Table~\ref{tab:d4}.
\begin{table}[htb]
\caption{Degree of the four-dimensional radial polynomial in $r$ for a test
particle of charge-to-mass ratio $e$ on a Kerr--Newman--(A)dS black hole,
beside its
five-dimensional counterpart, the degree of $P$ in \( x = r^{2} \), which
follows from \eqref{eq:pcorr}. Neither charge appears in any entry of either
column. The last column is the class of functions the four-dimensional
quadrature requires.}
\label{tab:d4}
\begin{ruledtabular}
\begin{tabular}{lccl}
 & $D=4$ & $D=5$ & solved by, in $D=4$ \\
\hline
 timelike, \ $\Lambda \neq 0$ & $6$ & $4$ & hyperelliptic, genus two \\
 null, \ $\Lambda \neq 0$     & $4$ & $3$ & elliptic \\
 timelike, \ $\Lambda = 0$    & $4$ & $3$ & elliptic \\
 null, \ $\Lambda = 0$        & $4$ & $3$ & elliptic \\
\end{tabular}
\end{ruledtabular}
\end{table}

Three features of the four-dimensional calculation are worth recording, and
each has its counterpart in Sec.~\ref{sec:rescaled}. First, neither charge
reaches the polar equation, exactly as neither reaches \eqref{eq:theta-eq}.
Second, in the radial polynomial the particle's charge touches only $r$,
$r^{2}$ and $r^{3}$, with $e^{2}$ confined to $r^{2}$, while the black hole's charge
touches only $r^{0}$ and $r^{2}$. The three highest coefficients carry
neither. Third, the leading coefficient of the timelike case is
\begin{equation} \label{eq:d4lead}
  \mbox{coefficient of } r^{6} \;=\; -\,\lambda_4\,\eps \,,
\end{equation}
which is \( p_4 = -\Lambda\eps \) of \eqref{eq:p43} with $\Lambda$ replaced by
$\lambda_4$. The same two parameters fix the degree in both dimensions, the
cosmological constant and the causal character, and in both the two charges
are invisible to them. Setting \( \eps = 0 \) or \( \lambda_4 = 0 \) drops the
degree to four in four dimensions and from four to three in five, which is the
pattern of the last three rows of Table~\ref{tab:d4}.

An effective potential for exactly
this problem, a charged particle on Kerr--Newman--(A)dS, is given in
Eq.~(48) of \cite{Vesely:2019itq}, where the turning points are left as the
roots of a polynomial of the sixth degree. Clearing the denominators of that
potential returns the coefficient \eqref{eq:d4lead}, a vanishing coefficient
of $r^{5}$, a coefficient of $r^{4}$ carrying neither charge, and the two
patterns just described for the particle's charge and the black hole's. The
two calculations are independent and they agree.

What separates the two cases is therefore the degree alone. The rule that a
cosmological constant raises the four-dimensional radial polynomial from
degree three or four to degree five or six, and the motion with it from
elliptic to hyperelliptic, is stated as such in the review
\cite{Lammerzahl:2015qps}. In five dimensions the natural radial variable is
\( x = r^{2} \), the degree never exceeds four whatever the charges, and one
Weierstrass $\wp$ suffices, which is the whole of Sec.~\ref{sec:bw}. In four
dimensions, with a cosmological constant, the timelike polynomial is of
degree six and the orbit generically lives on a Riemann surface of genus two.

The four-dimensional literature falls into place along the same two
parameters. With \( \Lambda_4 = 0 \) the charged problem is of degree four by
Table~\ref{tab:d4}, and it was integrated in elliptic functions in
\cite{Hackmann:2013pva}. With \( \Lambda_4 \neq 0 \) and a neutral
particle the degree is six, and the integration was carried out with the
Weierstrass $\wp$, $\zeta$ and $\sigma$ and with the Kleinian $\sigma$ in
\cite{Soroushfar:2016esy}, whose
Eq.~(61) records degree six for timelike orbits, on a surface of genus two,
and four for null ones. Both match the counts of Table~\ref{tab:d4}. Exact results for
particular classes of neutral orbits with \( \Lambda_4 \neq 0 \), spherical
and polar, are given in \cite{Kraniotis:2019ked}.

The remaining case is a charged particle with \( \Lambda_4 \neq 0 \), and we
have not found its orbits integrated in closed form. Charged trajectories in
that background are studied as electrogeodesics in \cite{Vesely:2019itq},
where the analysis is restricted to the equatorial plane and the symmetry
axis, and where the sixth-degree polynomial quoted above is left unsolved,
and in \cite{Gwak:2022xje}, where the treatment is numerical and directed at
the Lyapunov exponent and the chaos bound. Neither integrates the general
orbit.

The gap is worth naming precisely, because Table~\ref{tab:d4} says what it is
not. Since neither charge reaches the three highest coefficients, the charged
polynomial has the same degree, and the orbit therefore the same genus, as the
neutral one. The curve is generically of genus two in both cases, so the
construction of
\cite{Soroushfar:2016esy} applies to the charged problem as it stands. As
far as we have found, the four-dimensional case is open because it has not
been carried out, not because the charge makes it harder. The five-dimensional case runs the other way:
there the charge also leaves the degree alone, but the degree it leaves alone
is four, and Sec.~\ref{sec:bw} integrates it with the single function $\wp$.

\subsection{Outlook}\label{sec:outlook}

The four-dimensional problem of the preceding paragraph is the first thing
this work leaves open, and the one it says most about. A massive charged
particle on Kerr--Newman--(A)dS generically moves on a curve of genus two,
exactly as a neutral one does, so the construction of \cite{Soroushfar:2016esy} should carry
over, without any change to the underlying genus-two function theory. What a
degree count does not settle is the rest of it, i.e. the residues, the Abel
map and the normalization. Carrying it out would complete the
four-dimensional half of Table~\ref{tab:d4}.

The closed forms of Sec.~\ref{sec:bw} are written in the Mino parameter, in
which the radial and polar motions of a bound orbit are separately periodic,
with periods set by the real half-periods of the two Weierstrass functions.
The frequencies in coordinate time, and with them the periapsis precession
and the rate of frame dragging, follow in the standard way from those
periods together with the average rates of $T$ and $\ph_i$ over them.
Writing them out for the charged black hole, and reading off how the two
charges shift them, is immediate from \eqref{eq:solution} and
\eqref{eq:affine}.

Appendix~\ref{app:kg} goes as far as the behavior of the charged scalar at a
horizon, and no further. The radial equation \eqref{eq:KGrad} is that of
\cite{Wu:2009ug} under the dictionary recorded in the appendix, and the
quasinormal spectrum and the superradiant
amplification it governs are not treated here. The combination
\eqref{eq:KGhor} that controls the horizon exponents is the same bracket
that the orbital residues carry, which suggests the two problems should be
done together rather than separately.

The supersymmetric black hole of Sec.~\ref{sec:bps} deserves a treatment of
its own, and part of one exists. The uncharged orbits at equal rotations are
classified in \cite{Drawer:2020mpw}. What a charge adds there is the
condition \eqref{eq:bpsbracket}. A particle for which it vanishes loses the
double pole of its quadratures, but $P$ then has at least a double zero at
the horizon, which the particle approaches only asymptotically, if at all. These
orbits, and the near-horizon limit in which they live, are not examined
here.

\begin{acknowledgments}
{\"O}.~S.~is grateful to Ozan Tu\u{g}luk for his intangible support.
\end{acknowledgments}

\section*{Conflicts of Interest}

The authors declare no conflicts of interest.

\section*{AI Use Disclosure}

The authors used Claude Opus 5 and Claude Opus 5.5 (Anthropic) to assist with symbolic
calculations, derivations and cross-checks, and drafting and revising the
manuscript. OpenAI Codex (GPT-6) assisted with manuscript review and checks of equations.
The authors directed the work, reviewed the AI-assisted outputs, and verified the reported
results against their own derivations. The authors take
responsibility for the contents of the manuscript.

\section*{Data availability}

No experimental or observational data were used. Every result reported here is
analytic and is given in full in the text or in the parts of
Ref.~\cite{Sarioglu:2026fkx} that it cites. The symbolic verification
scripts are available from the corresponding author upon reasonable request.

\appendix
\section{The charged Klein--Gordon equation}\label{app:kg}

For completeness we record here what the body of the paper says about the
wave equation on the same background, because the separation that governs
the orbits governs the modes as well, and because the horizon factor it
produces is the one the orbital residues already carry.

The background \eqref{eq:cclp} carries a gauge field as well as a metric, so
its natural scalar is a charged one, and the complex Klein--Gordon equation
separates there. That is the result of \cite{Wu:2009ug}, whose Eqs.~(59) and
(60) are the separated radial and angular parts. Nothing below is new as a
separation. What this appendix records is what
Secs.~\ref{sec:hj}--\ref{sec:limits} say about those two equations, and in
particular about their behavior at a horizon.

A separated mode has the form
\( R(r)\,\Theta(\theta)\,\exp\bigl( -i\omega\tau + i m_i \ph_i \bigr) \),
with \( m_i \in \mathbb{Z} \) the azimuthal quantum numbers, and we write
$\mu$ and $e$ for the mass and the charge of the field. The separated equations are the operator form of
\eqref{eq:theta-eq} and \eqref{eq:r-eq} under \( E \to \omega \),
\( L_i \to m_i \), \( \eps \to -\mu^{2} \) and \( k = -K \), the only
replacement being
\begin{equation} \label{eq:KGquant}
  \Dr \left( \frac{\dd S_r}{\dd r} \right)^{\!2}
  \;\longrightarrow\;
  -\frac{1}{r}\frac{\dd}{\dd r}\!\left( r\,\Dr\,\frac{\dd}{\dd r} \right) ,
\end{equation}
which is \( p_r \to -i\,\dd/\dd r \) carried out in the Laplacian, whose
radial term carries the weight \( \sqrt{-g}\,g^{rr} \), together with its
polar counterpart, which carries \( \sqrt{-g}\,g^{\theta\theta} \). The radial
equation is then
\begin{equation} \label{eq:KGrad}
  -\frac{1}{r}\frac{\dd}{\dd r}\!\left( r\,\Dr\,\frac{\dd R}{\dd r} \right)
  + \widetilde{V}\bigl( r;\omega,m_i,-\mu^{2},e \bigr)\,R = k\,R \,,
\end{equation}
with $\widetilde{V}$ the potential \eqref{eq:Vtilde}. The choice
\( k = -K \) gives \eqref{eq:KGrad} and \eqref{eq:r-eq} the same right-hand
side, and the two then agree term by term. The same radial operator carries
Eq.~(59) of \cite{Wu:2009ug}, which uses the coordinates of \eqref{eq:ds2I}
and whose $M$, $Q$, $\chi_a$, $\chi_b$ and $1/l^{2}$ are our $m$, $q$,
$\Xia$, $\Xib$ and $-\lambda$. There the gauge potential is half of
\eqref{eq:gaugek} and the covariant derivative is \( \nabla + iqA \), where
ours is \( \nabla - ieA \), so the charge $q$ there is $-2e$. The separation
constant there is
\( \lambda_0^{2} = K + \bigl( \Xia\Xib\,\Ecal^{2} - E^{2} \bigr)/\lambda \),
with \( E = \omega \) and \( \Ecal = \omega - \lambda\,( a m_1 + b m_2 ) \).
With this dictionary \eqref{eq:KGrad} is that Eq.~(59) term by term.

The angular equation carries no charge. Neither $q$ nor $e$ appears in
\eqref{eq:theta-eq}, and none appears in Eq.~(60) of \cite{Wu:2009ug} either,
so the angular equation is Eq.~(A3) of \cite{Sarioglu:2026fkx} with $m_i$ in
place of $L_i$. Everything deduced from it there therefore stands unaltered,
i.e. its Fuchsian form in \( z := \sin^{2}\theta \), its four regular
singular points and Heun type, the reduction to three singular points and
hypergeometric solutions at \( a = b \) with the eigenvalue of its Eq.~(A7),
and the confluence to the spheroidal equation as \( \lambda \to 0 \). At fixed
$\omega$, neither charge enters the angular eigenvalue explicitly. In the
full quasinormal problem it can depend on them only indirectly, through the
frequency, which the radial boundary-value problem fixes. This is the
field-theoretic counterpart of the statement made in
Sec.~\ref{sec:polarsol} for the orbits.

The radial equation is where the charges show, and the horizon is where they
show most simply. A simple zero $r_+$ of $\Dr$ is a regular singular point of
\eqref{eq:KGrad}, near which \( R \sim (r-r_+)^{\sigma} \). Writing
\( y := r-r_+ \) and keeping the leading terms reduces \eqref{eq:KGrad} to
\( y^{2}R'' + yR' - \bigl[ A/\Dr'(r_+) \bigr] R = 0 \) with
\( A := \lim_{r \to r_+}(r-r_+)\widetilde{V} \), so that
\( \sigma^{2} = A/\Dr'(r_+) \). Of the five terms of \eqref{eq:Vtilde} only
the last is singular at $r_+$, and it carries a simple pole, so that
\begin{equation} \label{eq:KGsigma}
  A = -\,\frac{\Psq(r_+)^{2}}{\Dr'(r_+)} \,,
  \qquad
  \sigma = \pm\,\frac{i\,\Psq(r_+)}{\Dr'(r_+)} \,.
\end{equation}
By \eqref{eq:super} the numerator is the charged superradiance combination,
\begin{equation} \label{eq:KGhor}
  \sigma = \pm\,\frac{i\,\lch^{\tau}(r_+)}{\Dr'(r_+)}
     \left[\, \omega - \sum_{i=1}^{2}\Omega_i(r_+)\,m_i
            + e\,\Phi(r_+) \,\right] ,
\end{equation}
with $\Omega_i$ the angular velocities \eqref{eq:Omdef} divided by $r_0$,
i.e. those of \eqref{eq:horizon} shifted by $\lambda a_i$, and $\Phi$ the
electrostatic potential of \eqref{eq:super}, which is dimensionless. The
ingoing boundary condition
at the future horizon selects one of the two exponents whatever the sign of
that bracket. The sign of the bracket decides instead the sign of the flux
through the horizon, i.e. it is the local superradiant condition for a
charged scalar. Whether a
global superradiant mode exists is a separate question, since in anti-de
Sitter space that depends on the condition imposed at the boundary as
well. It is the same bracket that the residue
\eqref{eq:Chres} carries, so the wave equation and the orbits see a horizon
through one and the same combination. At \( q = 0 \) one has
\( \Psq \to V\Psi \) with \( V(r_+) = 2M \), and \eqref{eq:KGhor} becomes
Eq.~(A9) of \cite{Sarioglu:2026fkx}.

One case is excluded, and it is the one of Sec.~\ref{sec:bps}. When $\Dr$ has
a double zero at $r_s$, the last term of \eqref{eq:Vtilde} acquires a double
pole and \( \Dr'(r_s) \) vanishes, so that $r_s$ is an irregular singular
point of \eqref{eq:KGrad} and \eqref{eq:KGsigma} does not apply. The
exception is again the threshold of Sec.~\ref{sec:bps}. Suppose the mode
satisfies \( \Psq(r_s) = 0 \), i.e. $\omega$ and the $m_i$ make
\eqref{eq:bpsbracket} vanish when it is read with \( (E,\ell_1,\ell_2) \to (\omega,m_1,m_2) \),
\( \bar g \to g \) and \( \Lambda\alpha_i \to \lambda a_i \), which gives
\( \omega - \lambda\,( a m_1 + b m_2 ) - g\,( m_1 + m_2 ) + \sqrt{3}\,e = 0 \).
Then \( \Psq^{2} \) has a double zero at $r_s$ as well, and
\( \Psq^{2}/\Dr \) stays finite there. The last term of \eqref{eq:Vtilde}
does not drop out, but it loses its pole, and $r_s$ is a regular singular
point once more. Its exponents are not those of \eqref{eq:KGsigma},
however. With \( \Dr \approx \tfrac{1}{2}\Dr''(r_s)\,(r-r_s)^{2} \), the
leading terms of \eqref{eq:KGrad} form an equation of Euler type, whose
exponents obey
\( \sigma(\sigma+1) = 2\,\bigl[ \widetilde{V}(r_s) - k \bigr]/\Dr''(r_s) \),
with \( \widetilde{V}(r_s) \) the finite value of \eqref{eq:Vtilde} there.
The modes for which \eqref{eq:bpsbracket} vanishes are thus exactly the
ones for which the irregular singular point at $r_s$ becomes a regular one.
The orbits for which it vanishes lose their double pole in the same way, by
Sec.~\ref{sec:bps}, and approach the degenerate horizon only
asymptotically, if at all.


\begin{thebibliography}{0}%
\makeatletter
\providecommand \@ifxundefined [1]{%
 \@ifx{#1\undefined}
}%
\providecommand \@ifnum [1]{%
 \ifnum #1\expandafter \@firstoftwo
 \else \expandafter \@secondoftwo
 \fi
}%
\providecommand \@ifx [1]{%
 \ifx #1\expandafter \@firstoftwo
 \else \expandafter \@secondoftwo
 \fi
}%
\providecommand \natexlab [1]{#1}%
\providecommand \enquote  [1]{``#1''}%
\providecommand \bibnamefont  [1]{#1}%
\providecommand \bibfnamefont [1]{#1}%
\providecommand \citenamefont [1]{#1}%
\providecommand \href@noop [0]{\@secondoftwo}%
\providecommand \href [0]{\begingroup \@sanitize@url \@href}%
\providecommand \@href[1]{\@@startlink{#1}\@@href}%
\providecommand \@@href[1]{\endgroup#1\@@endlink}%
\providecommand \@sanitize@url [0]{\catcode `\\12\catcode `\$12\catcode
  `\&12\catcode `\#12\catcode `\^12\catcode `\_12\catcode `\%12\relax}%
\providecommand \@@startlink[1]{}%
\providecommand \@@endlink[0]{}%
\providecommand \url  [0]{\begingroup\@sanitize@url \@url }%
\providecommand \@url [1]{\endgroup\@href {#1}{\urlprefix }}%
\providecommand \urlprefix  [0]{URL }%
\providecommand \Eprint [0]{\href }%
\providecommand \doibase [0]{https://doi.org/}%
\providecommand \selectlanguage [0]{\@gobble}%
\providecommand \bibinfo  [0]{\@secondoftwo}%
\providecommand \bibfield  [0]{\@secondoftwo}%
\providecommand \translation [1]{[#1]}%
\providecommand \BibitemOpen [0]{}%
\providecommand \bibitemStop [0]{}%
\providecommand \bibitemNoStop [0]{.\EOS\space}%
\providecommand \EOS [0]{\spacefactor3000\relax}%
\providecommand \BibitemShut  [1]{\csname bibitem#1\endcsname}%
\let\auto@bib@innerbib\@empty
\end{thebibliography}%


\begin{thebibliography}{99}

\bibitem{Sarioglu:2026fkx}
{\"O}.~Sar{\i}o{\u{g}}lu and E.~Y{\i}lmaz,
``Geodesics of the five-dimensional Kerr-(A)dS black hole in closed form,''
\arxiv{2610.26242}.

\bibitem{Chong:2005hr}
Z.~W.~Chong, M.~Cveti\v{c}, H.~L\"u and C.~N.~Pope,
``General non-extremal rotating black holes in minimal five-dimensional gauged
supergravity,''
\mbox{\href{https://dx.doi.org/10.1103/PhysRevLett.95.161301}{{\em Phys.\ Rev.\ Lett.} {\bfseries 95}, 161301 (2005)}};
\arxiv{hep-th/0506029}.

\bibitem{Contreras:2020kgy}
E.~Contreras, \'A.~Rinc\'on, G.~Panotopoulos and P.~Bargue\~no,
``Geodesic analysis and black hole shadows on a general non-extremal rotating
black hole in five-dimensional gauged supergravity,''
\mbox{\href{https://dx.doi.org/10.1016/j.aop.2021.168567}{{\em Annals Phys.} {\bfseries 432}, 168567 (2021)}};
\arxiv{2010.03734}.

\bibitem{Paranjape:2016oly}
S.~Paranjape and S.~Reimers,
``Dynamics of test particles in the five-dimensional, charged, rotating
Einstein-Maxwell-Chern-Simons spacetime,''
\mbox{\href{https://dx.doi.org/10.1103/PhysRevD.94.124003}{{\em Phys.\ Rev.\ D} {\bfseries 94}, 124003 (2016)}};
\arxiv{1609.03557}.

\bibitem{Drawer:2020mpw}
J.-C.~Drawer and S.~Grunau,
``Geodesic motion around a supersymmetric AdS$_5$ black hole,''
\mbox{\href{https://dx.doi.org/10.1140/epjc/s10052-020-8101-9}{{\em Eur.\ Phys.\ J.\ C} {\bfseries 80}, 536 (2020)}};
\arxiv{2002.05481}.

\bibitem{Igata:2010ny}
T.~Igata, T.~Koike and H.~Ishihara,
``Constants of Motion for Constrained Hamiltonian Systems: A Particle around a
Charged Rotating Black Hole,''
\mbox{\href{https://dx.doi.org/10.1103/PhysRevD.83.065027}{{\em Phys.\ Rev.\ D} {\bfseries 83}, 065027 (2011)}};
\arxiv{1005.1815}.

\bibitem{Wu:2009ug}
S.~Q.~Wu,
``Separability of massive field equations for spin-0 and spin-1/2 charged
particles in the general non-extremal rotating charged black holes in minimal
five-dimensional gauged supergravity,''
\mbox{\href{https://dx.doi.org/10.1103/PhysRevD.80.084009}{{\em Phys.\ Rev.\ D} {\bfseries 80}, 084009 (2009)}};
\arxiv{0906.2049}.

\bibitem{Eickhoff:2018msh}
K.~Eickhoff and S.~Reimers,
``Dynamics of test particles in the five-dimensional G\"odel spacetime,''
\mbox{\href{https://dx.doi.org/10.1103/PhysRevD.98.044050}{{\em Phys.\ Rev.\ D} {\bfseries 98}, 044050 (2018)}};
\arxiv{1801.02250}.

\bibitem{Grunau:2017uwv}
S.~Grunau, H.~Neumann and S.~Reimers,
``Geodesic motion in the five-dimensional Myers-Perry-AdS spacetime,''
\mbox{\href{https://dx.doi.org/10.1103/PhysRevD.97.044011}{{\em Phys.\ Rev.\ D} {\bfseries 97}, 044011 (2018)}};
\arxiv{1711.02933}.

\bibitem{Myers:1986un}
R.~C.~Myers and M.~J.~Perry,
``Black Holes in Higher Dimensional Space-Times,''\\
\mbox{\href{https://dx.doi.org/10.1016/0003-4916(86)90186-7}{{\em Annals Phys.} {\bfseries 172}, 304 (1986)}}.

\bibitem{Hawking:1998kw}
S.~W.~Hawking, C.~J.~Hunter and M.~M.~Taylor-Robinson,
``Rotation and the AdS/CFT correspondence,''
\mbox{\href{https://dx.doi.org/10.1103/PhysRevD.59.064005}{{\em Phys.\ Rev.\ D} {\bfseries 59}, 064005 (1999)}};
\arxiv{hep-th/9811056}.

\bibitem{Gibbons:2004uw}
G.~W.~Gibbons, H.~L\"u, D.~N.~Page and C.~N.~Pope,
``The General Kerr-de Sitter metrics in all dimensions,''
\mbox{\href{https://dx.doi.org/10.1016/j.geomphys.2004.05.001}{{\em J.\ Geom.\ Phys.} {\bfseries 53}, 49--73 (2005)}};
\arxiv{hep-th/0404008}.

\bibitem{Davis:2005ys}
P.~Davis, H.~K.~Kunduri and J.~Lucietti,
``Special symmetries of the charged Kerr-AdS black hole of D=5 minimal gauged supergravity,''
\mbox{\href{https://dx.doi.org/10.1016/j.physletb.2005.09.062}{{\em Phys.\ Lett.\ B} {\bfseries 628}, 275--280 (2005)}};
\arxiv{hep-th/0508169}.

\bibitem{Mino:2003yg}
Y.~Mino,
``Perturbative approach to an orbital evolution around a supermassive black
hole,''
\mbox{\href{https://dx.doi.org/10.1103/PhysRevD.67.084027}{{\em Phys.\ Rev.\ D} {\bfseries 67}, 084027 (2003)}};
\arxiv{gr-qc/0302075}.

\bibitem{Biermann:1865}
G.~G.~A.~Biermann,
``Problemata quaedam mechanica functionum ellipticarum ope soluta,''
\href{https://doi.org/10.18452/108}{Ph.D.\ thesis, Friedrich-Wilhelms-Universit\"at zu Berlin (1865)}.

\bibitem{WhittakerWatson}
E.~T.~Whittaker and G.~N.~Watson,
{\em A Course of Modern Analysis}, 4th ed.
(Cambridge University Press, Cambridge, 1927).

\bibitem{Greenhill:1892}
A.~G.~Greenhill,
{\em The Applications of Elliptic Functions}
(Macmillan and Co., London, 1892).

\bibitem{Frolov:2003en}
V.~P.~Frolov and D.~Stojkovi\'c,
``Particle and light motion in a space-time of a five-dimensional rotating
black hole,''
\mbox{\href{https://dx.doi.org/10.1103/PhysRevD.68.064011}{{\em Phys.\ Rev.\ D} {\bfseries 68}, 064011 (2003)}};
\arxiv{gr-qc/0301016}.

\bibitem{Gutowski:2004yv}
J.~B.~Gutowski and H.~S.~Reall,
``General supersymmetric AdS$_5$ black holes,''
\mbox{\href{https://dx.doi.org/10.1088/1126-6708/2004/04/048}{{\em JHEP} {\bfseries 04}, 048 (2004)}};
\arxiv{hep-th/0401129}.

\bibitem{Vesely:2019itq}
J.~Vesel\'y and M.~\v{Z}ofka,
``The Kerr--Newman--(anti-)de Sitter spacetime: Extremal configurations and
electrogeodesics,''
\mbox{\href{https://dx.doi.org/10.1007/s10714-019-2639-6}{{\em Gen.\ Rel.\ Grav.} {\bfseries 51}, 156 (2019)}}.

\bibitem{Lammerzahl:2015qps}
C.~L\"ammerzahl and E.~Hackmann,
``Analytical Solutions for Geodesic Equation in Black Hole Spacetimes,''
\mbox{\href{https://dx.doi.org/10.1007/978-3-319-20046-0_5}{{\em Springer Proc.\ Phys.} {\bfseries 170}, 43--51 (2016)}};
\arxiv{1506.01572}.

\bibitem{Hackmann:2013pva}
E.~Hackmann and H.~Xu,
``Charged particle motion in Kerr-Newmann space-times,''\\
\mbox{\href{https://dx.doi.org/10.1103/PhysRevD.87.124030}{{\em Phys.\ Rev.\ D} {\bfseries 87}, 124030 (2013)}};
\arxiv{1304.2142}.

\bibitem{Soroushfar:2016esy}
S.~Soroushfar, R.~Saffari, S.~Kazempour, S.~Grunau and J.~Kunz,
``Detailed study of geodesics in the Kerr-Newman-(A)dS spacetime and the
rotating charged black hole spacetime in $f(R)$ gravity,''
\mbox{\href{https://dx.doi.org/10.1103/PhysRevD.94.024052}{{\em Phys.\ Rev.\ D} {\bfseries 94}, 024052 (2016)}};
\arxiv{1605.08976}.

\bibitem{Kraniotis:2019ked}
G.~V.~Kraniotis,
``Gravitational redshift/blueshift of light emitted by geodesic test
particles, frame-dragging and pericentre-shift effects, in the
Kerr--Newman--de Sitter and Kerr--Newman black hole geometries,''
\mbox{\href{https://dx.doi.org/10.1140/epjc/s10052-021-08911-5}{{\em Eur.\ Phys.\ J.\ C} {\bfseries 81}, 147 (2021)}};
\arxiv{1912.10320}.

\bibitem{Gwak:2022xje}
B.~Gwak, N.~Kan, B.~H.~Lee and H.~Lee,
``Violation of bound on chaos for charged probe in Kerr-Newman-AdS black
hole,''
\mbox{\href{https://dx.doi.org/10.1007/JHEP09(2022)026}{{\em JHEP} {\bfseries 09}, 026 (2022)}};
\arxiv{2203.07298}.

\end{thebibliography}
\end{document}